\documentclass[journal,10 pt]{IEEEtran}
\usepackage{array}
\usepackage{makecell}
\usepackage{cite}
\usepackage{amsmath,amssymb,amsfonts}
\usepackage{algorithmic}
\usepackage{graphicx}
\usepackage{textcomp}
\usepackage{xcolor}
\usepackage{mathtools}
\usepackage{cite}
\usepackage{booktabs}
\usepackage{bm}
\usepackage{adjustbox,bm}
\usepackage{subcaption}
\usepackage{multirow}
\usepackage{pifont}
\usepackage{tikz}
\usepackage[justification=centering]{caption}
\usetikzlibrary{fit,tikzmark,arrows.meta,calc}
\usepackage{threeparttable}
\usepackage[caption=false,font=footnotesize,labelfont=sf,textfont=sf]{subfig}
\usepackage{amsthm}
\newtheorem{corollary}{Corollary}
\theoremstyle{plain}
\newtheorem{proposition}{Proposition}
\def\BibTeX{{\rm B\kern-.05em{\sc i\kern-.025em b}\kern-.08em
    T\kern-.1667em\lower.7ex\hbox{E}\kern-.125emX}}
\begin{document}

\title{MMSE-based Channel Conversion Across Zak-OTFS Configurations}

\author{Faraz~Barati,~Ronny~Hadani,~and~Jeffrey~G.~Andrews%
\thanks{F. Barati, R. Hadani, and J. G. Andrews are with The University of Texas at Austin, Austin, TX, USA.
F. Barati and J. G. Andrews are with the Department of Electrical and Computer Engineering,
and R. Hadani is with the Department of Mathematics. All are with 6G@UT and the Wireless Networking and Communication Group (WNCG). Ronny Hadani is also with Cohere Technologies
Inc., San Jose, CA, USA. (e-mail: faraz.barati@utexas.edu,
hadani@math.utexas.edu, jandrews@ece.utexas.edu).

Manuscript last updated: \today.}}

\maketitle

\begin{abstract}
Zak-transform-based orthogonal time frequency space (Zak-OTFS) modulation is a recently discovered waveform that is stable in dynamic environments for both communication and sensing. Zak-OTFS is really a family of waveforms, depending on the choice of pulse-shaping filter, information grid, and Doppler period.  Regarding pulse shaping, a Sinc (or Sinc-like) filter is well-suited for data transmission and a more localized Gaussian filter is preferred for channel estimation and sensing. Using both, such as in integrated sensing and communication (ISAC), is difficult because the effective delay--Doppler (DD) channel observed with one filter cannot be used directly with another: the pilots and data using different filters leak into each other within a single frame.  To overcome this, we propose a minimum mean squared error (MMSE) filter that maps a noisy effective-channel observation under one pulse-shaping filter, information grid, and DD period to a denoised estimate of the effective channel under another set of configurations.  Importantly, the MMSE mapping does not require individual parameters of each propagation path. We further propose a single-frame structure with Gaussian-shaped pilots and Sinc-shaped data symbols, with closed-form pilot-data cross-channels that account for leakage and allows it to be mitigated. Simulations show improved spectral efficiency through better pilot utilization at low-to-moderate signal-to-noise ratio, with performance that can approach that of perfect channel state information.
\end{abstract}
\begin{IEEEkeywords}
Zak-OTFS, MMSE Estimation, ISAC.
\end{IEEEkeywords}
\section{Introduction}
\begin{figure}[b]
    \centering
    \boxed{\includegraphics[width=1\linewidth, trim = 5cm 4cm 3.8cm 4cm, clip]{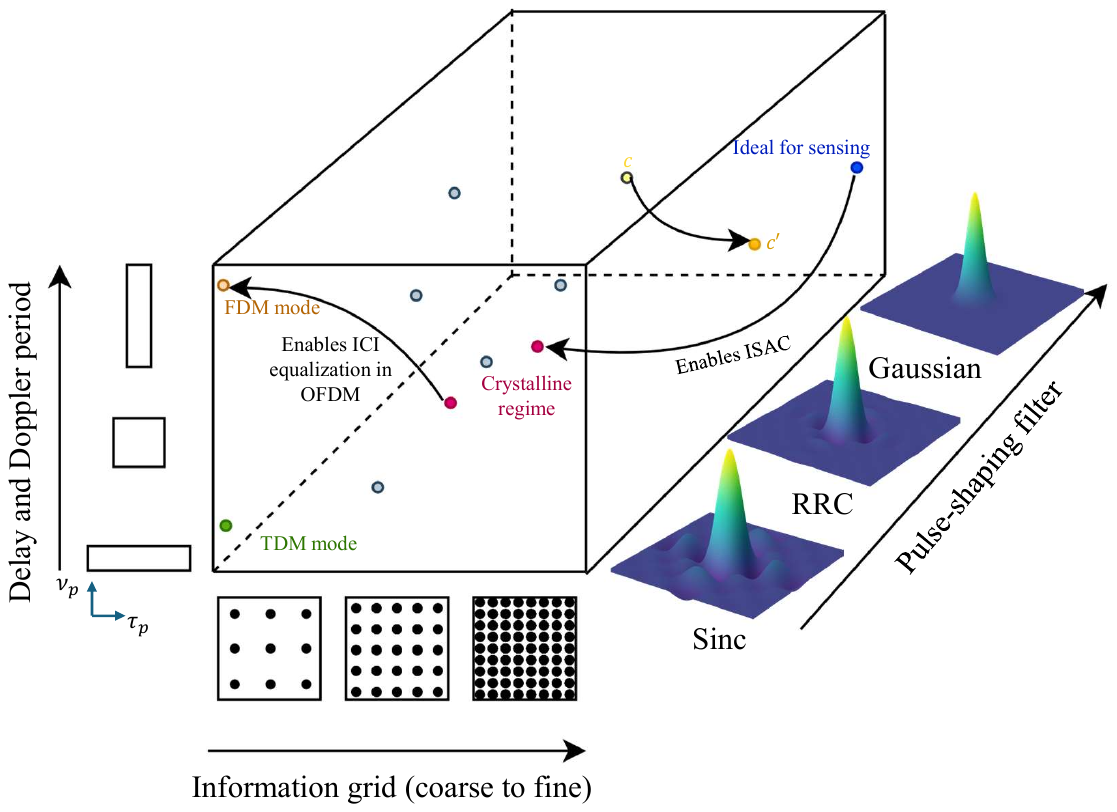}}
    \caption{Zak-OTFS manifold based on different pulse-shaping filters, information grids and delay-Doppler periods.}
    \label{fig:paradigm}
\end{figure}

Zak-transform-based orthogonal time frequency space (Zak-OTFS) uses quasi-periodic delay--Doppler (DD) pulses called \emph{pulsones}, which expose the underlying DD  grid structure of the channel. In the time domain, a pulsone is a pulse train modulated by a tone. As a result, Zak-OTFS performs stably in  high-mobility scenarios as compared to other waveforms~\cite{otfs,BestReadingsOTFS,Hadani2018OTFSarxiv}. Zak-OTFS defines a family of modulation schemes characterized by three main design choices: the delay and Doppler periods, the information grid, and the pulse-shaping filter. The periods should be chosen so that the effective channel spreads in delay and Doppler lie within one period, which is known as the crystallization condition. Under this condition, the input--output (I/O) relation is predictable: the response to a single pilot suffices to characterize the channel across the entire frame. The information grid is the discretized DD plane on which the information symbols are placed. Its delay and Doppler resolutions are set by the signal bandwidth and frame duration, respectively, while the periods determine how many grid points fit within one period. The pulse-shaping filter controls the pulsone's confinement within its allotted time and bandwidth~\cite{zak_io}. Different filters trade off localization, sidelobe levels, and orthogonality on the information grid, which in turn affect I/O relation estimation and data detection. Hence, different operating points offer different tradeoffs, which can be exploited through a unified framework that converts information from one operating point to another, as illustrated in Fig~\ref{fig:paradigm}.

\subsection{Pulse shaping: the data transmission vs. sensing tradeoff}

Sinc filters are well suited to communication because of their structure. In the DD domain, they have nulls at all nonzero points of the information grid, which gives orthogonal signaling among data symbols without bandwidth or time expansion. The tradeoff is that obtaining these nulls requires slowly decaying sidelobes. This complicates channel estimation, because the pilot region must be large enough to capture most of the pulse energy. In contrast, Gaussian filters decay super-exponentially, far faster than Sinc, and are highly localized in both time and frequency, which makes them well suited for channel estimation. However, they lack the sinc's periodic nulls, so they are not orthogonal and thus introduce inter-symbol interference. Among the filters investigated in the literature, the Gaussian achieves the lowest empirical channel estimation normalized mean squared error (NMSE), at the expense of orthogonality, consistent with its optimal joint localization~\cite{predictability,Gginc}.

Varying these design choices yields a family of modulation schemes with distinct operating characteristics. For example, OFDM can be viewed as Zak-OTFS with the minimum delay period and a Sinc pulse-shaping filter~\cite{Zak_over_ofdm}. Understanding the relationships among these operating points can therefore enable flexible waveform design. A Gaussian filter could reduce pilot overhead for channel estimation, while a Sinc filter could support data transmission. This flexibility could also enable integrated sensing and communication (ISAC), where sensing requires long observation intervals and wide bandwidths for fine DD resolution, while communication does favor shorter symbols. As a specific example, Zak-OTFS could be used for channel estimation and sensing, while conventional cyclic-prefic orthogonal frequency division multiplexing (CP-OFDM) is used for data transmission and equalization. This is attractive because one-tap equalization in CP-OFDM is optimal when inter-symbol interference (ISI) and inter-carrier interference (ICI) are negligible, and it is low-complexity. Moreover, most of the existing communication systems are already built on CP-OFDM, so replacing the waveform would be costly~\cite{Zak_over_ofdm}. Standard systems do not estimate ISI and ICI. They rely on the numerology (subcarrier spacing and CP length) to keep them negligible, and adaptation strategies only partly address this~\cite{schnider}. Zak-OTFS, in contrast, captures these interferences in its input-output relation, so they can be acquired and equalized~\cite{fbMIMOzak,Zak_over_ofdm,Zak_vs_ofdm}. Using the channel acquired with Zak-OTFS to support CP-OFDM data transmission is therefore well motivated.
 
The relationships among true effective channels induced by different pulse-shaping filters and information grids remain largely unexplored. In particular, using distinct filters for pilots and data within the same frame, or estimating a coarse-grid channel from observations on a finer grid, requires a framework for converting channel estimates between parameter configurations. We seek a conversion method that (i) is linear in the observations, consistent with the linear I/O relation and with low complexity, (ii) requires only second-order channel statistics, and (iii) accounts for noise and the information lost through filtering. Since the effective channels under different filters are linear transformations of the same physical channel, they are jointly distributed with a known cross-covariance, and the linear minimum mean squared error (MMSE) estimator meets these criteria. It is optimal among linear estimators in the mean-squared-error sense and, equivalently up to a scaling of the estimate, maximizes the signal-to-interference-plus-noise ratio of the converted channel. Its design and practical integration remain open questions, and, even when conversion is unnecessary, its potential to suppress estimation noise and improve performance at low SNR warrants investigation.

\subsection{Background and Related Works}
The early work in~\cite{mcvsZak} identified the crystallization regime for Zak-OTFS, where the I/O relation is predictable and non-fading, and showed that the filters act on the signal through a two-dimensional twisted convolution. Since the signals are quasi-periodic, a single period on the information grid fully describes them, so the twisted convolution reduces to a finite sum over grid points and can be written as a matrix product. It studied the Sinc and root raised cosine (RRC) filters, whose tails decay slowly enough to cause DD aliasing. In a practical frame carrying both pilot and data, a slowly decaying pilot leaves energy outside the estimation window, which causes an NMSE floor~\cite{comp2}, and its tails also interfere with the data. Building on this, \cite{predictability} proposed a single frame that carries both pilot and data, and showed that a Gaussian filter is well localized for channel estimation. The Gaussian filter, however, is not orthogonal on the information grid, so each symbol leaks into its neighbors and causes inter-symbol interference even when the channel is perfectly known. The Gauss-Sinc filter in~\cite{Gginc} serves both estimation and communication, with sidelobes low enough for data detection and a decay fast enough to remain localized. Although this is a good compromise, it is not necessarily the optimal filter for both tasks, and it may be just one point in the space of available filters.

The filter strongly shapes the effective channel, which is the focus of~\cite{ps_filter_des} and \cite{hermit_bf}. The former observes that a localized pulse keeps the I/O relation close to the physical channel, which favors sensing, while  grid orthogonality avoids inter-symbol interference, which favors detection, and designs filters that are localized, orthogonal on the  grid, and free of time and bandwidth expansion. The latter frames DD pulse design as the trade-off imposed by the Balian-Low theorem, with Sinc and Gaussian at the two extremes, and builds pulses from a Hermite basis with closed-form I/O relation and noise covariance. Both works show that the filter changes the effective channel, which motivates relating channels observed under different filters. The delay and Doppler periods also change what a frame observes: \cite{sensfast} showed that frames with different periods see the same channel differently, since propagation paths via reflectors whose delay and Doppler shifts fall outside a frame's periods are aliased to wrapped positions. Our conversion assumes the spreads lie within the periods of both grids, so that aliasing does not arise.

One way to move between filters is to estimate the physical path parameters and rebuild the effective channel under the new filter. This is the model-dependent approach of~\cite{zak_io}, applied with a different filter after per-path estimation, and it becomes costly with fractional delays and Dopplers. The model-free approach of the same work avoids per-path estimation, but it recovers the effective channel only within the observed window of the pilot and filter used. Hybrid methods~\cite{hybridzak} combine the two, but they still require path detection and gain estimation to switch filters, and they do not address filter mismatch. Separately, \cite{unbiased_ISAC} maps radar phase-coded sequences to DD-domain waveforms that serve as spread pilots, allowing sensing and communication to share the same resources within Zak-OTFS, but it does not address converting the channel between filters or  grids. Once an effective channel is available under the desired filter or grid, it fully determines the DD I/O matrix and its banded structure in the time or frequency domain~\cite{dualzak}, so it can be used directly by low-complexity receivers.
\subsection{Contributions}
We propose an MMSE-based channel conversion method that maps the effective DD channel observed under one set of system parameters to the effective channel under another set. Specifically:
\begin{itemize}
    \item We formulate a DD-domain MMSE filter that transforms a noisy effective-channel observation into a denoised estimate for a different pulse-shaping filter, information grid, and delay–Doppler period. Our framework requires no individual path parameters and yields a fixed MMSE filter determined solely by the pulse-shaping filters.
    \item We extend the estimate beyond the observed window, which recovers channel energy outside it and lowers the error floor at high SNR.
    \item We propose a single-frame structure in which the pilot and data use different pulse-shaping filters. We derive closed-form expressions for the cross-channels between Gaussian and Sinc pulses and we re-compute the MMSE filter by taking the pilot-data leakage into consideration.
   \item We evaluate bit error rate (BER), spectral efficiency (SE) and, NMSE for several filter choices, under both the single-frame structure and separate pilot and data frames.
\end{itemize}

Simulation results show that the proposed method yields substantial gains in the low-to-moderate SNR regime. Although it captures some channel energy that falls outside the observed window, this is not its primary benefit. The method can bring performance close to that achieved with perfect channel state information (CSI): estimate the channel using a localized pulse in the crystalline regime on a sufficiently fine grid, then transmit data in the non-crystalline regime on a coarser grid. This approach effectively applies radar-style channel estimation to communication, or uses the Zak-OTFS channel representation to communicate and equalize FDM.

We also show that the same frame structure can be used for data and pilots. When leakage is high, successive interference cancellation can further improve performance. Finally, using a Gaussian pulse for data transmission concentrates most of the energy within a smaller observed window, improving pilot utilization. This gain comes at the cost of converting the channel representation to a different pulse-shaping filter.
\section{System Model}
A doubly-spread wireless channel exhibits both time and frequency selectivity. 
For a transmitted time-domain signal $s_{\mathrm{td}}(t)$, the corresponding received signal $r_{\mathrm{td}}(t)$ 
after propagation through such a channel can be expressed as in \cite{doublyspread}
\begin{equation}
    r_{\mathrm{td}}(t) = 
    \iint h_{\mathrm{phy}}(\tau,\nu)\, s_{\mathrm{td}}(t-\tau)\,
    e^{j2\pi\nu (t-\tau)} \, d\tau\, d\nu + n_{\mathrm{td}}(t),
\end{equation}
where $h_{\mathrm{phy}}(\tau,\nu)$ denotes the physical delay–Doppler domain channel response and 
$n_{\mathrm{td}}(t)$ is additive white Gaussian noise (AWGN). 
For a multi-path environment with $L$ discrete propagation paths, 
$h_{\mathrm{phy}}(\tau,\nu)$ can be modeled as
\begin{equation}
\label{eq:physchan}
    h_{\mathrm{phy}}(\tau,\nu) 
    = \sum_{i=1}^{L} h_i\, \delta(\tau - \tau_i)\, \delta(\nu - \nu_i),
\end{equation}
where $h_i$, $\tau_i$, and $\nu_i$ denote the complex gain, delay, 
and Doppler shift associated with the $i$-th path, respectively.
Zak-OTFS carries information on quasi-periodic pulses in the DD domain. These pulses repeat with period $\tau_p$ along delay and $\nu_p = 1/\tau_p$ along Doppler \cite{zak_io}, and the information-bearing ones sit on the information grid
\begin{equation}
    \Lambda_{\rm dd} = \{(k\tau_p/M,l\nu_p/N)|k,l \in \mathbb{Z} \}.
\end{equation}
In the time domain, a DD pulse appears as a pulse train multiplied by a tone, which is why it is called a pulsone \cite{otfs_book,mcvsZak}. For a pulse placed at $\left(\tfrac{k\tau_p}{M}, \tfrac{l\nu_p}{N}\right)$, with bandwidth $B = \tfrac{M}{\tau_p}$ and duration $T = \tfrac{N}{\nu_p}$, we can write

\begin{equation}
\begin{aligned}
\phi_{\rm dd}^{k,l}(\tau,\nu)=
\sum_{n \in \mathbb{Z}} \sum_{m \in \mathbb{Z}}
e^{j 2\pi \frac{nl}{N}}
&\delta\!\left(\tau-n\tau_{p}-\frac{k\tau_{p}}{M}\right)  \\
&\delta\!\left(\nu-m\nu_{p}-\frac{l\nu_{p}}{N}\right).
\end{aligned}
\end{equation}

The integers $M$ and $N$ are chosen so that the time-domain realization of a DD pulse has duration $T = N \tau_p$ and bandwidth $B = M \nu_p$. Transmission starts from an array of information symbols $x[k,l]$, with $k = 0, \ldots, M-1$ and $l = 0, \ldots, N-1$. Superposing the corresponding pulses gives the DD signal that holds all $M\times N$ symbols:
\begin{equation}
    x_{\rm dd}(\tau,\nu) = \sum_{k = 0}^{M-1}\sum_{l = 0}^{N-1}x[k,l]\phi_{\rm dd}^{k,l}(\tau,\nu).
\end{equation}
The same signal can be obtained by extending the discrete symbol array over the whole information grid:
\begin{align}
x_{\rm dd}[k,l] &\triangleq e^{j\frac{2\pi}{N}\lfloor k/M\rfloor\, l}\, x[k \bmod M,\; l \bmod N], \label{xdd_kl}\\
x_{\rm dd}(\tau,\nu) &\triangleq \sum_{k,l\in\mathbb{Z}} x_{\rm dd}[k,l]\,\delta\!\left(\tau-\tfrac{k\tau_p}{M}\right)\delta\!\left(\nu-\tfrac{l\nu_p}{N}\right). \label{xdd_cont}
\end{align}
This signal is itself quasi-periodic, meaning
\begin{equation}
x_{\mathrm{dd}}(\tau + n\tau_p, \nu + m\nu_p)
= e^{j2\pi n\nu\tau_p} \, x_{\mathrm{dd}}(\tau, \nu) 
\quad \forall n,m \in \mathbb{Z}.
\end{equation}
To keep the transmission within the intended bandwidth and duration, the signal is shaped by a transmit filter $w_{\rm tx}(\tau,\nu)$ through a twisted convolution. For two DD functions $a(\tau,\nu)$ and $b(\tau,\nu)$, the twisted convolution is
\[
\begin{aligned}
c(\tau,\nu)
&= a(\tau,\nu) \ast_\sigma b(\tau,\nu) \\[-2pt]
&\hspace{-0.5cm}= \!\!\int_{-\infty}^{\infty}\!\;\!\!\int_{-\infty}^{\infty}
a(\tau',\nu')\, b(\tau-\tau',\,\nu-\nu')\,
e^{j2\pi \nu'(\tau-\tau')} d\tau' d\nu'.
\end{aligned}
\]

The pulse-shaped DD signal is therefore
\begin{equation}
    x_{\rm dd}^{w_{\rm tx}}(\tau,\nu) \triangleq 
w_{\rm tx}(\tau,\nu) \ast_\sigma x_{\rm dd}(\tau,\nu).
\end{equation}
Twisted convolution keeps quasi-periodicity intact, so $x_{\rm dd}^{w_{\rm tx}}(\tau,\nu)$ is quasi-periodic too. Applying the inverse Zak transform $\left( \mathcal{Z}_t^{-1} \right)$ to it yields the time-domain signal that is actually sent \cite{otfs_book}:
\begin{equation}
    s_{\rm td}(t) = \mathcal{Z}_t^{-1}\!(x_{\rm dd}^{w_{\rm tx}}(\tau,\nu)) = \sqrt{\tau_p}\int_0^{\nu_p}x_{\rm dd}^{w_{\rm tx}}(t,\nu)d\nu .
\end{equation}
At the receiver, the Zak transform $\left( \mathcal{Z}_t \right)$ of the received signal $r_{\rm td}(t)$ gives its DD representation~\cite{otfs_book}:
\begin{equation}
    y_{\rm dd}(\tau,\nu) = \mathcal{Z}_t\{r_{\rm td}(t)\} = \sqrt{\tau_p} \sum_{n \in Z} r_{\rm td}(\tau + n \tau_p) e^{- j 2 \pi n \nu \tau_p}.
\end{equation}
The receiver then applies matched filtering with the DD pulse $w_{\rm rx}(\tau,\nu)$:
\begin{equation}
y_{\rm dd}^{w_{\rm rx}}(\tau,\nu) 
= w_{\rm rx}(\tau,\nu) \ast_\sigma y_{\rm dd}(\tau,\nu).    
\end{equation}
The output $y_{\rm dd}^{w_{\rm rx}}(\tau,\nu)$ is quasi-periodic for the same reason as above. The noise passes through the same filter, so the equivalent DD noise is $n^{w_{\rm rx}}_{\rm dd}(\tau,\nu) = w_{\rm rx}(\tau,\nu) \ast_\sigma n_{\rm dd}(\tau,\nu)$, where $n_{\rm dd}(\tau,\nu) = \mathcal{Z}_t\{n_{\rm td}(t)\}$. Sampling $y_{\rm dd}^{w_{\rm rx}}(\tau,\nu)$ on the information grid $\Lambda_{\rm dd}$ gives
\begin{equation}\label{ydd_kl}
    y_{\rm dd}[k,l] = y_{\rm dd}^{w_{\rm rx}}\!\left(
\tau = \tfrac{k\tau_p}{M},\;
\nu = \tfrac{l\nu_p}{N}\right), \forall k,l \in \mathbb{Z}.
\end{equation}
Combining (\ref{xdd_kl})--(\ref{ydd_kl}), the SISO Zak-OTFS I/O relation between $x_{\rm dd}[k,l]$ and $y_{\rm dd}[k,l]$ takes the form \cite{zak_io}
\begin{align}
y_{\rm dd}[k,l]
&= h_{\mathrm{eff}}[k,l] \ast_\sigma x_{\rm dd}[k,l]
+ n_{\rm dd}[k,l] \nonumber \\
&= \sum_{k',l'\in\mathbb{Z}}
h_{\mathrm{eff}}[k',l']\,x_{\mathrm{dd}}[k-k',\,l-l']
\notag \\
&\quad \times e^{j \tfrac{2\pi}{MN} l'(k-k')}
+ n_{\mathrm{dd}}[k,l].
\label{eq:zak_io}
\end{align}
The discrete noise and effective channel are the  grid samples
\begin{subequations}\label{eq:heff_definition}
\begin{align}
n_{\mathrm{dd}}[k,l]
&\triangleq n_{\mathrm{dd}}^{w_{\mathrm{rx}}}\!\left(\tau=\frac{k\tau_p}{M},\,\nu=\frac{l\nu_p}{N}\right), \label{eq:noisedd}\\
h_{\mathrm{eff}}[k,l]
&\triangleq h_{\mathrm{eff}}\!\left(\tau=\frac{k\tau_p}{M},\,\nu=\frac{l\nu_p}{N}\right), \label{eq:Ed}
\end{align}
\end{subequations}
and the continuous effective DD channel they come from is
\begin{equation}
    h_{\mathrm{eff}}(\tau,\nu)= w_{\mathrm{rx}}(\tau,\nu) \ast_{\sigma} h_{\mathrm{phy}}(\tau,\nu) \ast_{\sigma} w_{\mathrm{tx}}(\tau,\nu). \label{eq:heff_cont}
\end{equation}
Given the transmit filter $w_{\rm tx}(\tau, \nu)$, the matched receive filter is \cite{optimal_receiver}
\begin{equation}
    w_{\rm rx}(\tau,\nu) = e^{j2\pi \nu \tau}\; w_{\rm tx}^\ast(-\tau,-\nu).
\end{equation}

Because $y_{\rm dd}[k,l]$ is quasi-periodic, the symbols $x[k,l]$ for $k = 0, 1, \ldots, M-1$ and $l = 0, 1, \ldots, N-1$ can be detected from the received samples over those same index ranges. The I/O relation can then be put in matrix form: the $\rm MN \times 1$ received vector equals an $\rm MN \times MN$ effective channel matrix applied to the $\rm MN \times 1$ vector of transmitted symbols, plus noise,
\begin{equation}
    \mathbf{y} = \mathbf{H}\mathbf{x} + \mathbf{n}
    \label{eq:sisomat}
\end{equation}
with $\mathbf{y}\in \mathbb{C}^{\rm MN \times 1}$, $\mathbf{x}\in \mathbb{C}^{\rm MN \times 1}$, $\mathbf{n}\in \mathbb{C}^{\rm MN \times 1}$, $\mathbf{H}\in \mathbb{C}^{\rm MN \times MN}$.

\section{Methodology}
\label{sec:methodology}
\begin{figure}
    \centering
\boxed{\includegraphics[width=1\linewidth, trim = 5.2cm 6.9cm 4.8cm 3cm,clip]{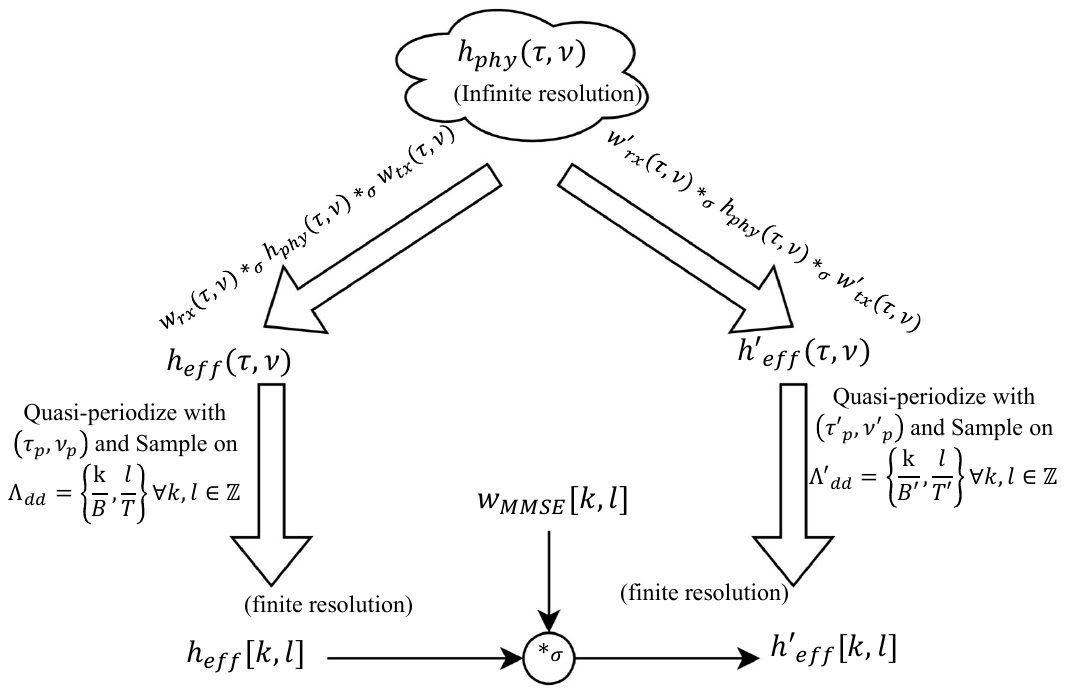}}
    \caption{Conversion concept using a DD filter.}
    \label{fig:meth}
\end{figure}

We first derive the MMSE channel estimator, then propose a shared frame for joint pilot and data transmission. Fig~\ref{fig:meth} illustrates the conversion: the physical channel is pulse-shaped and sampled under two configurations, and we design a DD filter to map one representation to the other.

 Let the effective channel for the transmit pulse-shaping filter $w$, after accounting for the individual paths, be
\begin{equation}
h_{\mathrm{eff}}^{w}(\tau,\nu)=\sum_{i=1}^L h_i\,e^{j2\pi\nu_i(\tau-\tau_i)}\,A^{w}(\tau,\nu;\tau_i,\nu_i),
\label{eq:heff-per-path}
\end{equation}
similar to equation (24) in\cite{Gginc}. The physical channel is random, and the effective channels obtained with different pulse-shaping filters are different linear transformations of the same underlying random variable $h_{\rm phy}$. The main purpose is to estimate a clean channel from a noisy observation with different parameters.

\subsection{Fixed Information Grid and Periods with Different Filters}
For now we assume that the information grid and the periods for the observed channel and the estimating channel are the same. Let $Y(\tau,\nu)$ denote the noisy effective channel of pulse-shaping filter $w(\tau,\nu)$ and $X(\tau,\nu)$ the clean effective channel of the pulse-shaping filter $w'(\tau,\nu)$:
\begin{align}
Y(\tau,\nu) &= h_{\rm eff}^{ w}(\tau,\nu) + n_{\rm dd}(\tau,\nu),\\
X(\tau,\nu) &= h_{\rm eff}^{ w'}(\tau,\nu).
\end{align}
The MMSE estimator of $X(\tau,\nu)$ from $Y(\tau,\nu)$ is $\hat X(\tau,\nu) = \mathbb{E}[X(\tau,\nu)|Y(\tau,\nu)]$. We implement it as a linear filter $w_{\rm MMSE}(\tau,\nu)$ applied to the observed DD-domain signal $y_{\mathrm{\rm dd}}(\tau,\nu)=h_{\mathrm{eff}}^{w}(\tau,\nu)+n_{\mathrm{\rm dd}}(\tau,\nu)$ through a twisted convolution:
\begin{equation}
\begin{aligned}
\hat h_{\mathrm{eff}}^{w'}(\tau,\nu)
&= w_{\rm MMSE}(\tau,\nu) \ast_{\sigma} y_{\mathrm{\rm dd}}(\tau,\nu) \\
&\hspace{-1.5cm}= \iint w_{\rm MMSE}(\tau',\nu')\,
y_{\mathrm{\rm dd}}(\tau-\tau',\nu-\nu')\,
e^{j2\pi\nu'(\tau-\tau')}\,d\tau'\,d\nu'.
\end{aligned}
\end{equation}
\begin{proposition}\label{prop:wh}
Assume the channel and noise are zero-mean and mutually uncorrelated. Then the optimal linear MMSE filter satisfies the Wiener--Hopf equation~\cite{WHpf}, written with twisted convolution as
\begin{equation}
\begin{aligned}
&\iint w_{\rm MMSE}(\tau',\nu')\,
R_Y(\tau-\tau',\nu-\nu';\tau,\nu)\,
e^{j2\pi\nu'(\tau-\tau')}\, d\tau'\, d\nu'\\
&\hspace{2cm}= R_{XY}(\tau,\nu;\tau,\nu).
\end{aligned}
\label{eq:wiener-hopf-dd}
\end{equation}
\end{proposition}
\begin{proof}
See Appendix~\ref{app:wh}.
\end{proof}

\begin{proposition}\label{prop:perpath}
Suppose the per-path parameters are known and the path gains are zero-mean and mutually uncorrelated, i.e., $\mathbb{E}[h_ih_k^*]=P_i\delta[i-k]$. Then the autocorrelation and cross-correlation of the effective channels under different pulse-shaping filters are
\begin{equation}
\begin{aligned}
&\hspace{-0cm}R_{h_{\mathrm{eff}}^{w}}(\tau_1,\nu_1;\tau_2,\nu_2)
= \sum_{i=1}^{L} P_i\, e^{j2\pi\nu_i(\tau_1-\tau_2)}\,A^{w}(\tau_1,\nu_1;\tau_i,\nu_i)\,\\
&\hspace{5cm}A^{w^*}(\tau_2,\nu_2;\tau_i,\nu_i),
\label{eq:Rh-per-path}
\end{aligned}
\end{equation}
\begin{equation}
\begin{aligned}
R_{h_{\mathrm{eff}}^{w'}h_{\mathrm{eff}}^{w}}(\tau_1,\nu_1;\tau_2,\nu_2)
&= \sum_{i=1}^{L} P_i\, e^{j2\pi\nu_i(\tau_1-\tau_2)}\,A^{w'}(\tau_1,\nu_1;\tau_i,\nu_i)\,\\&\hspace{2cm}A^{w^*}(\tau_2,\nu_2;\tau_i,\nu_i).
\label{eq:Rxy-per-path}
\end{aligned}
\end{equation}
\end{proposition}
\begin{proof}
See Appendix~\ref{app:perpath}.
\end{proof}

These expressions require the delays $\tau_i$, Dopplers $\nu_i$, and powers $P_i$ of the paths. This is an unrealistic assumption: if the per-path parameters were known at the receiver, we could reconstruct the channel directly and would not need MMSE estimation.

We relax this assumption by using a uniform prior when the channel is unknown, treating each delay-Doppler point as equally likely to contain a reflector. A more informative prior, such as one learned from the pilot, can be used later.

\begin{proposition}\label{prop:scatter}
Relaxing the per-path knowledge assumption, the cross-correlation and autocorrelation for an output point $\mathbf p=(\tau_1,\nu_1)$ and observed points $\mathbf q=(\tau_2,\nu_2)$, $\mathbf q'=(\tau_3,\nu_3)$ are
\begin{align}
R_{XY}(\mathbf p,\mathbf q)
&=\iint \mathcal S(\tau_0,\nu_0)\,
e^{j2\pi\nu_0(\tau_1-\tau_2)}\, \notag\\
&\quad A^{w'}(\mathbf p;\tau_0,\nu_0)\,
A^{w^*}(\mathbf q;\tau_0,\nu_0)\,d\tau_0\,d\nu_0 ,
\label{eq:Rxy-integral}
\end{align}
\begin{align}
R_Y(\mathbf q,\mathbf q')
&=\iint \mathcal S(\tau_0,\nu_0)\,
e^{j2\pi\nu_0(\tau_2-\tau_3)}\, \notag\\
&\hspace{-2cm}\quad A^{w}(\mathbf q;\tau_0,\nu_0)\,
A^{w^*}(\mathbf q';\tau_0,\nu_0)\,d\tau_0\,d\nu_0
+ R_{n_{\mathrm{\rm dd}}}(\mathbf q,\mathbf q'),
\label{eq:Rh-integral}
\end{align}
where $\mathcal S(\tau_0,\nu_0)\ge 0$ is the DD power density (scattering function), normalized so that $\iint \mathcal S(\tau_0,\nu_0)\,d\tau_0\,d\nu_0=\sum_{i=1}^{L}P_i=1$. For the uniform prior, $\mathcal S(\tau_0,\nu_0)=1/(\tau_p\nu_p)$ over the DD fundamental region.
\end{proposition}
\begin{proof}
See Appendix~\ref{app:scatter}.
\end{proof}

\begin{corollary}\label{cor:mmse-matrix}
Sampling all quantities on the information grid, the linear MMSE estimator of Proposition~\ref{prop:wh} takes the matrix form
\begin{equation}
\label{eq:mmse-matrix}
\hat{\mathbf h}_{\rm eff}^{w'} = \mathbf R_{XY}\,\mathbf R_{Y}^{-1}\,\mathbf y_{\rm dd},
\end{equation}
where $\hat{\mathbf h}_{\mathrm{eff}}^{w'},\,\mathbf y_{\mathrm{dd}}\in \mathbb{C}^{MN\times 1}$ and $\mathbf R_{XY},\,\mathbf R_{Y}\in \mathbb{C}^{MN\times MN}$. The covariance matrices are extracted as
\begin{equation}
\mathbf R_{XY}[k'N+l'+1,\,kN+l+1]
= R_{XY}\Big(\tfrac{k'\tau_p}{M},\tfrac{l'\nu_p}{N};\tfrac{k\tau_p}{M},\tfrac{l\nu_p}{N}\Big),
\end{equation}
with $k,k'\in\{0,1,\dots,M-1\}$ and $l,l'\in\{0,1,\dots,N-1\}$, and $\mathbf R_{Y}$ is defined analogously from $R_{Y}(\cdot;\cdot)$. The range of $\mathbf R_{XY}$ can be extended to cover a larger support of the channel, so that more of its energy is captured.
\end{corollary}
\begin{proof}
Stacking the samples and applying the orthogonality principle to the vector error gives $\mathbf W\mathbf R_Y=\mathbf R_{XY}$. The matrix $\mathbf R_Y$ includes the noise covariance, so it is positive definite and invertible, which gives $\mathbf W=\mathbf R_{XY}\mathbf R_Y^{-1}$.
\end{proof}

The estimator in~\eqref{eq:mmse-matrix} takes the standard linear MMSE form. What the Zak-OTFS setting adds is the formulation of filter and grid conversion as an estimation problem, together with closed-form expressions for the required covariances that do not rely on per-path knowledge.
\subsection{Extension to Different Information Grid and Periods}
We now consider the case in which the observed channel and the estimating channels use different delay and Doppler periods and information grids. Let
\begin{equation}
c=(w,B,T,\tau_p,\nu_p), \qquad
c'=(w',B',T',\tau_p',\nu_p'),    
\end{equation}
denote the configurations for the observed and estimating channels respectively. Let $Y(\tau,\nu)$ denote the noisy effective channel observed on the first grid and $X(\tau,\nu)$ the clean effective channel on the second grid:
\begin{align}
Y(\tau,\nu) &= h_{\rm eff}^{c}(\tau,\nu) + n_{\rm dd}(\tau,\nu),\\
X(\tau,\nu) &= h_{\rm eff}^{c'}(\tau,\nu).
\end{align}
The estimation problem is the same as before, except that it now accounts for the differences between configurations $\mathbf{c}$ and $\mathbf{c}'$. Given the noisy observation in one configuration,
we seek the optimal MMSE DD filter
$w_{\rm MMSE}(\tau,\nu)$ for estimating the effective channel in another configuration:
\begin{equation}
\begin{aligned}
\hat h_{\rm eff}^{c'}(\tau,\nu)
&= w_{\rm MMSE}(\tau,\nu) \ast_{\sigma} y_{\rm dd}(\tau,\nu) \\
&\hspace{-1.5cm}= \iint w_{\rm MMSE}(\tau',\nu')\,
y_{\rm dd}(\tau-\tau',\nu-\nu')\,
e^{j2\pi\nu'(\tau-\tau')}\,d\tau'\,d\nu'.
\end{aligned}
\end{equation}
The filter acts on the continuous DD signal, so the periods and  grids enter only when the observation and the estimate are sampled. 
Without loss of generality (as shown in Appendix~\ref{app:general}) we can find the covariance functions in the same manner as before when $w$ and $w'$ are replaced with $c$ and $c'$ respectively.
Hence, using the same notation as before, for an output point $\mathbf p=(\tau_1,\nu_1)$ and observed points $\mathbf q=(\tau_2,\nu_2)$, $\mathbf q'=(\tau_3,\nu_3)$,
\begin{align}
R_{XY}(\mathbf p,\mathbf q)
&=\iint_{\mathcal D} \mathcal S(\tau_0,\nu_0)\,
e^{j2\pi\nu_0(\tau_1-\tau_2)}\, \notag\\
&\quad A^{c'}(\mathbf p;\tau_0,\nu_0)\,
A^{c^*}(\mathbf q;\tau_0,\nu_0)\,d\tau_0\,d\nu_0 ,
\end{align}
\begin{align}
R_Y(\mathbf q,\mathbf q')
&=\iint_{\mathcal D} \mathcal S(\tau_0,\nu_0)\,
e^{j2\pi\nu_0(\tau_2-\tau_3)}\, \notag\\
&\hspace{-2cm}\quad A^{c}(\mathbf q;\tau_0,\nu_0)\,
A^{c^*}(\mathbf q';\tau_0,\nu_0)\,d\tau_0\,d\nu_0
+ R_{n_{\rm dd}}(\mathbf q,\mathbf q').
\end{align}
\begin{figure*}[t]
    \centering
    \boxed{\includegraphics[width=0.8\linewidth,height = 0.25\linewidth]{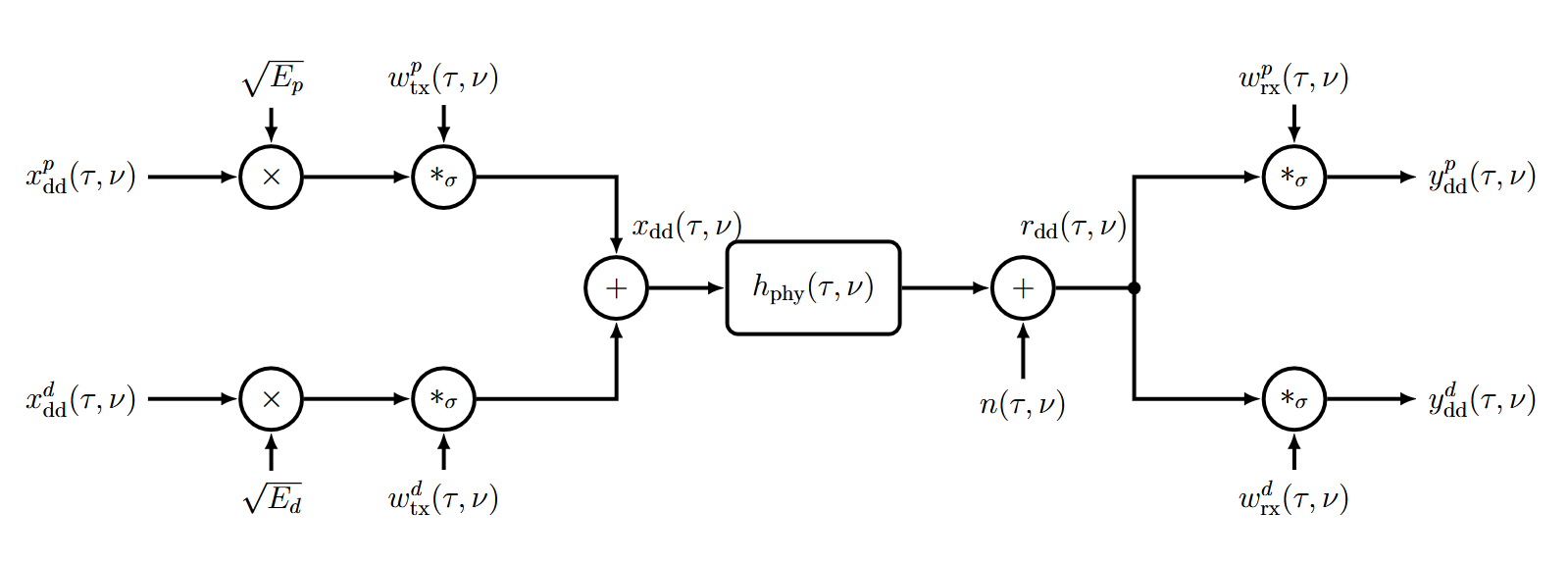}}
    \caption{System model for same frame for pilot and data with different pulse shaping filters, $w_{\rm tx}$ and $w_{\rm rx}$.}
    \label{fig:sameframe_model}
\end{figure*}
Now we need to sample the observations where sampling the observation occurs on its own  grid and the estimate on its own  grid,
\begin{align}
\tau &= \tfrac{k\tau_p}{M}, & \nu &= \tfrac{l\nu_p}{N}, & M &= \tau_p B, & N &= \nu_p T,\\
\tau' &= \tfrac{k'\tau_p'}{M'}, & \nu' &= \tfrac{l'\nu_p'}{N'}, & M' &= \tau_p' B', & N' &= \nu_p' T',
\end{align}
where $k\in\{0,1,\dots,M-1\}$, $k'\in\{0,1,\dots,M'-1\}$, $l\in\{0,1,\dots,N-1\}$,$l'\in\{0,1,\dots,N'-1\}$. The MMSE estimator then becomes
\begin{equation}
\label{eq:MMSEgeneral}
\hat{\mathbf h}_{\rm eff}^{c'}
= \mathbf R_{XY}\,\mathbf R_{Y}^{-1}\,\mathbf y_{\rm dd},
\end{equation}
where
\begin{align}
&\hspace{-0.5cm}\mathbf R_{XY}[k'N'+l'+1,\,kN+l+1]
=\nonumber \\ &\hspace{1cm}R_{XY}\Big(\tfrac{k'\tau_p'}{M'},\tfrac{l'\nu_p'}{N'};\tfrac{k\tau_p}{M},\tfrac{l\nu_p}{N}\Big)
\in\mathbb C^{M'N'\times MN},
\end{align}
and $\mathbf R_{Y}\in\mathbb C^{MN\times MN}$ is defined analogously from $R_{Y}(\cdot;\cdot)$ on the observation  grid. The row index of $\mathbf R_{XY}$ uses the stride $N'$ of the target grid.

\subsection{Same Frame System Model}

When pilots and data are transmitted in separate frames, the proposed ideas are straightforward to implement, However, extending this model to same-frame transmission with different pulse-shaping filters for the pilot and data is difficult. We therefore propose the structure shown in Fig~\ref{fig:sameframe_model}.

The transmitted signal can be viewed as the superposition of two branches: a pilot branch pulse-shaped by the pilot filter and a data branch pulse-shaped by the data filter. The signal $x_{\rm dd}^{p}(\tau,\nu)$ is a unit-energy pilot consisting of a single impulse in the DD domain. The data signal $x_{\rm dd}^{d}(\tau,\nu)$ is also unit energy. Their respective energies are set by scaling the signals by $\sqrt{E_p}$ and $\sqrt{E_d}$, where $E_p$ and $E_d$ denote the pilot and data energies. We prevent pilot--data overlap by reserving a pilot region and guard bands in the DD domain. The two branches are then pulse-shaped using their respective filters, $w_{\rm tx}^{p}(\tau,\nu)$ and $w_{\rm tx}^{d}(\tau,\nu)$, summed, and transmitted through the channel:
\begin{align}
x_{\mathrm{dd}}(\tau,\nu)
&= \sqrt{E_p}\,
w_{\mathrm{tx}}^{p}(\tau,\nu)
*_{\sigma} x_{\mathrm{dd}}^{p}(\tau,\nu)
\nonumber\\
&\quad+
\sqrt{E_d}\,
w_{\mathrm{tx}}^{d}(\tau,\nu)
*_{\sigma} x_{\mathrm{dd}}^{d}(\tau,\nu).
\end{align}

At the receiver, the received signal consists of the channel-filtered pilot and data components, together with noise:
\begin{align}
r_{\mathrm{dd}}(\tau,\nu)
={}& h_{\mathrm{phy}}(\tau,\nu) *_{\sigma}
\Big(
\sqrt{E_p}\,
w_{\mathrm{tx}}^{p}(\tau,\nu)
*_{\sigma} x_{\mathrm{dd}}^{p}(\tau,\nu)
\nonumber\\
&\quad+
\sqrt{E_d}\,
w_{\mathrm{tx}}^{d}(\tau,\nu)
*_{\sigma} x_{\mathrm{dd}}^{d}(\tau,\nu)
\Big)
+n(\tau,\nu).
\end{align}

To separate the pilot and data components, we split the received signal into two branches. Each branch applies the receive filter matched to its corresponding transmit pulse-shaping filter: $w_{\rm rx}^{p}(\tau,\nu)$ for the pilot branch and $w_{\rm rx}^{d}(\tau,\nu)$ for the data branch.
For $a,b \in \{p,d\}$, define the branch-$a$-receive / branch-$b$-transmit effective channel and noise as:
\begin{align}
h_{\mathrm{eff}}^{ab}(\tau,\nu) \;\triangleq\;& w_{\mathrm{rx}}^{a}(\tau,\nu) *_{\sigma} h_{\mathrm{phy}}(\tau,\nu) *_{\sigma} w_{\mathrm{tx}}^{b}(\tau,\nu),\\
n_{\mathrm{dd}}^{a}(\tau,\nu) \;\triangleq\;& w_{\mathrm{rx}}^{a}(\tau,\nu) *_{\sigma} n(\tau,\nu) .
\end{align}
An interesting avenue is opened here for investigating what choice of filter other than matched filter can be employed to further optimize the performance. This method will result in having cross talks between the two different pulse shaping filters. 
Then, compactly, for each receive branch $a\in\{p,d\}$,
\begin{equation}
y_{\mathrm{dd}}^{a}(\tau,\nu) = \sqrt{E_p}\, h_{\mathrm{eff}}^{ap} *_{\sigma} x_{\mathrm{dd}}^{p}
+ \sqrt{E_d}\, h_{\mathrm{eff}}^{ad} *_{\sigma} x_{\mathrm{dd}}^{d} + n_{\mathrm{dd}}^{a}.
\label{eq:y-general}
\end{equation}
Setting $a=b$ recovers the matched (self) channels $h_{\mathrm{eff}}^{pp}, h_{\mathrm{eff}}^{dd}$;
the cross terms $h_{\mathrm{eff}}^{pd}, h_{\mathrm{eff}}^{dp}$ describe data-into-pilot and
pilot-into-data leakage. Using the expression in~\eqref{eq:physchan} we expand the twisted convolutions in $h_{\mathrm{eff}}^{ab}$, for any $a,b\in\{p,d\}$,
\begin{equation}
h_{\mathrm{eff}}^{ab}(\tau,\nu) = \sum_{i=1}^{L} h_i\, e^{j2\pi\nu_i(\tau-\tau_i)}\,
I_i^{ab(1)}(\tau)\, I_i^{ab(2)}(\tau,\nu),
\label{eq:heff-generic}
\end{equation}
where $w_{\rm tx}^{b}(\tau,\nu)=w_1^b(\tau)w_2^b(\nu)$, $w_{\rm rx}^{a}(\tau,\nu)=w_1^a(\tau)w_2^a(\nu)$, and
\begin{align}
I_i^{ab(1)}(\tau) &\triangleq \int w_1^{a^*}(-\tau')\, w_1^{b}(\tau-\tau_i-\tau')\, e^{-j2\pi\nu_i\tau'}\,d\tau', \\
I_i^{ab(2)}(\tau,\nu) &\triangleq \int w_2^{a^*}(-\nu')\, w_2^{b}(\nu-\nu'-\nu_i)\, e^{j2\pi\nu'\tau}\,d\nu'.
\end{align}
Eq.~\eqref{eq:heff-generic} is the single generic template for all four channels
$pp,pd,dp,dd$. The closed form solution for the cross talks for when a Gaussian pilot and Sinc data are used have been given in Appendix~\ref{app:GS_proof}.
\begin{figure*}[t]
    \centering
    \begin{subfigure}[t]{0.45\textwidth}
        \centering
        \includegraphics[width=\linewidth, trim=5.5cm 5.5cm 5.5cm 5.5cm, clip]{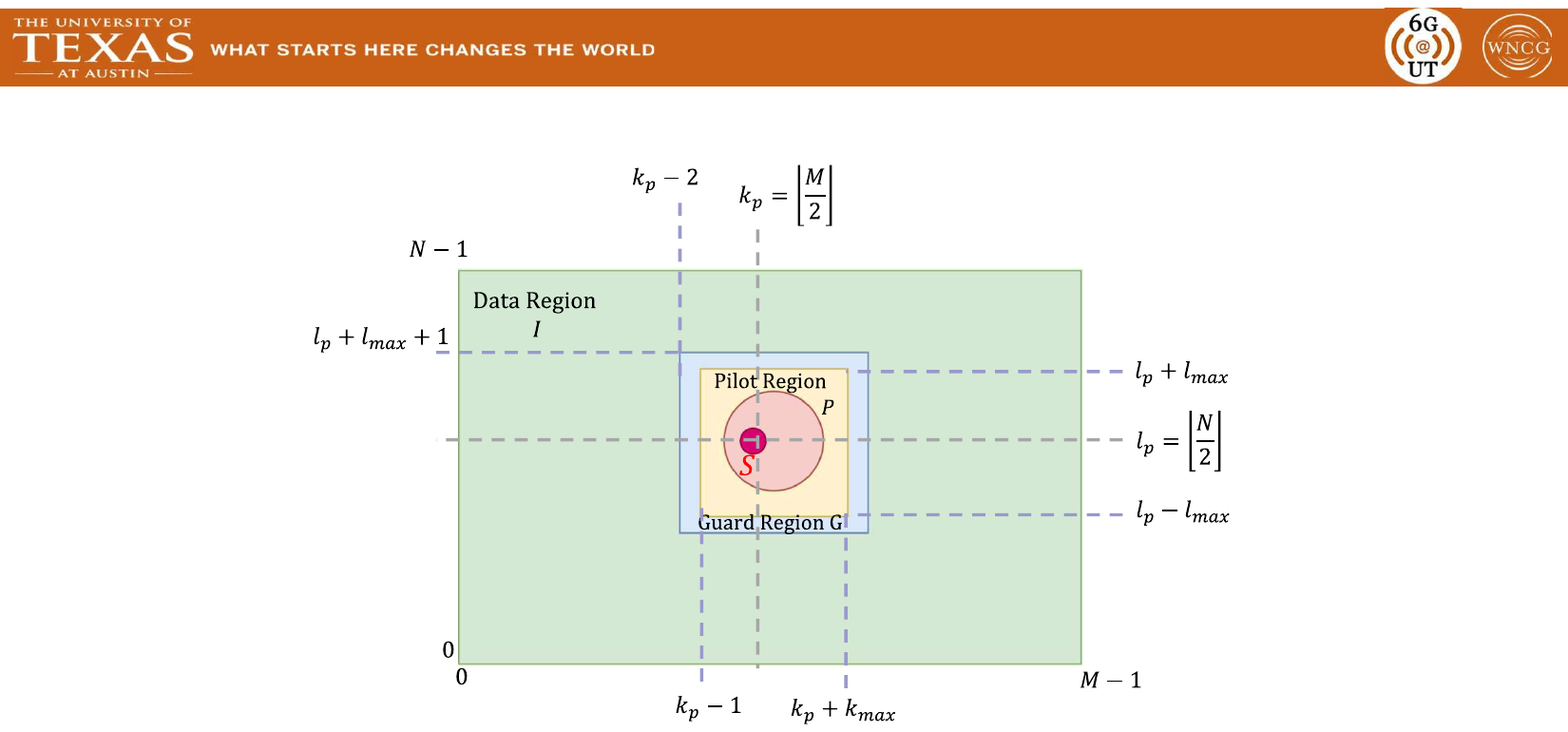}
        \caption{Gaussian pilot frame.}
        \label{fig:gauss_frame}
    \end{subfigure}
    \hfill
    \begin{subfigure}[t]{0.45\textwidth}
        \centering
        \includegraphics[width=\linewidth, trim=5.5cm 5.5cm 5.5cm 5.5cm, clip]{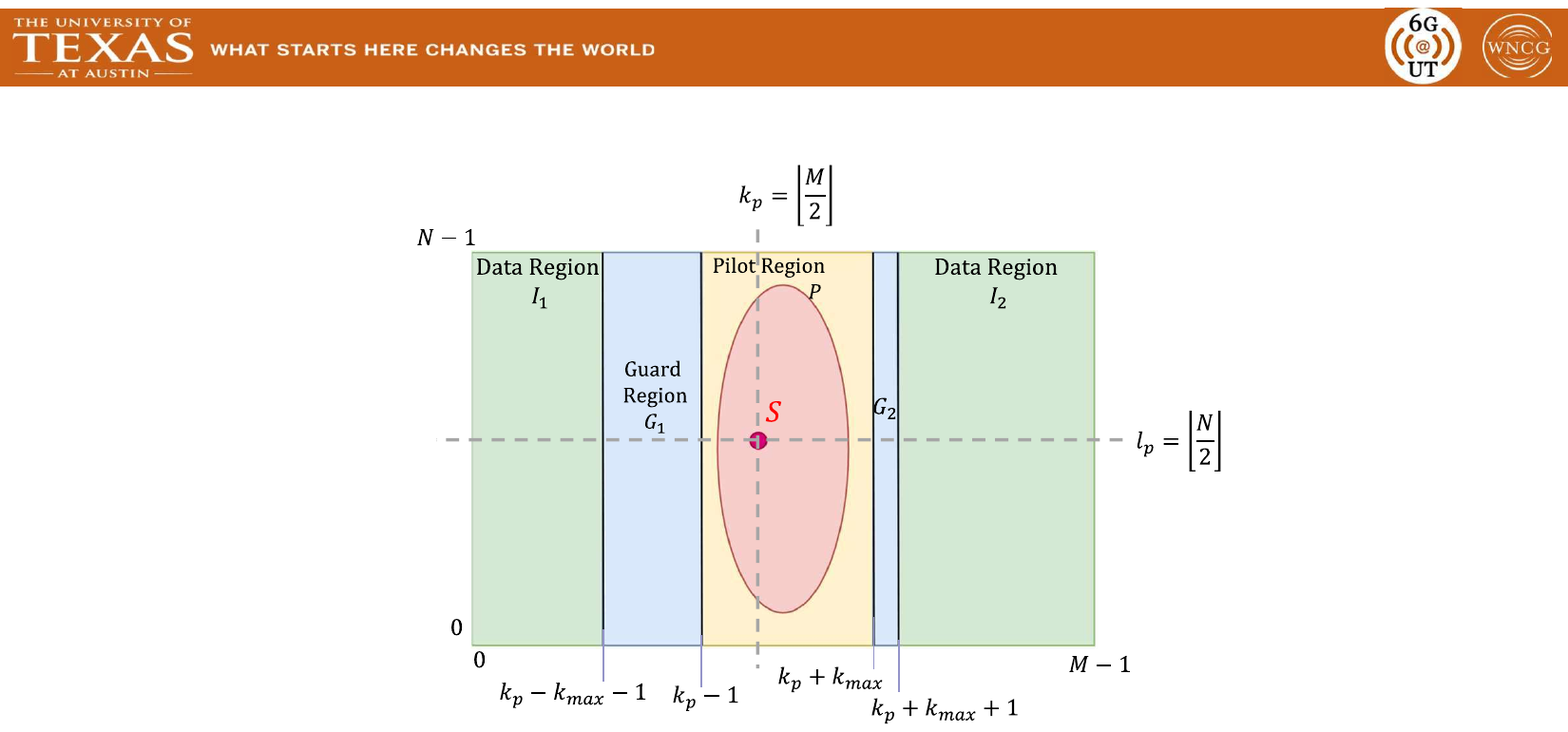}
        \caption{Sinc and Gauss-Sinc pilot frame.}
        \label{fig:Sinc_ginc_frame}
    \end{subfigure}
    \caption{Frame structure with the pilot region $P$, guard regions $G$, and data regions $I$ on the $M\times N$ DD grid, with the pilot $S$ at $(k_p,l_p)=(\lfloor M/2\rfloor,\lfloor N/2\rfloor)$.The pilot, guard, and data regions are denoted by 
$\mathcal{P}=\bigcup_i P_i$, 
$\mathcal{G}=\bigcup_i G_i$, and 
$\mathcal{I}=\bigcup_i I_i$, respectively.}
    \label{fig:frame_structure}
\end{figure*}
\subsection{Re-deriving the MMSE in the presence of cross talk}
In the pilot branch the receiver sees the Gaussian-probed pilot channel
$h_{\mathrm{eff}}^{pp}$, the data leaking through the cross channel
$h_{\mathrm{eff}}^{pd}$, and noise. The target is the Sinc-probed data channel
$h_{\mathrm{eff}}^{dd}$. With the observation normalized by $\sqrt{E_p}$,
\begin{align}
Y(\tau,\nu) &= h_{\mathrm{eff}}^{pp}(\tau,\nu) + \ell^{pd}(\tau,\nu) + n^p_{\mathrm{dd}}(\tau,\nu),
\\
X(\tau,\nu) &= h_{\mathrm{eff}}^{dd}(\tau,\nu),
\end{align}
where $\ell^{pd}(\tau,\nu)\triangleq h_{\mathrm{eff}}^{pd}\ast_{\sigma} x_{\mathrm{dd}}^{d}(\tau,\nu),
$ is the data leakage. As shown in Appendix~\ref{app:reder}, the effect of the interference could be merged with noise and that occurs by simply adding the noise covariance matrix and the leakage covariance matrices together. In essence, the MMSE is the solution of:
\begin{equation}
\begin{aligned}
&\iint w_{\rm MMSE}(\tau',\nu')e^{j2\pi\nu'(\tau-\tau')}\\&\Big[R_{pp}(\tau-\tau',\nu-\nu';\tau,\nu)+R_{n'}(\tau-\tau',\nu-\nu';\tau,\nu)\Big]\,
\,d\tau'\,d\nu'\\
&\hspace{4cm}=R_{dd,pp}(\tau,\nu;\tau,\nu)
\end{aligned}
\label{eq:wiener-hopf-ct}
\end{equation}
where $R_{n'}(.;.) = R_n(.;.) + R_{\ell}(.;.)$. This reveals that the formulation is the same as in~\eqref{eq:wiener-hopf-dd}, so the steps in Appendices~\ref{app:perpath}, and \ref{app:scatter} can be applied to obtain a closed-form matrix solution analogous to~\eqref{eq:mmse-matrix}.

\subsection{Removing the Pilot Leakage from the Data Branch}

The MMSE filter of the previous subsection suppresses the effect of cross-talk on the channel estimate. The same method can be used to cancel the cross-talk at the detector, similar to a successive interference cancellation method~\cite{comp2}. To do so, we design a second MMSE estimator, whose target is the pilot-to-data channel $h_{\rm eff}^{dp}(\tau,\nu)$ and whose observation is the same pilot response. The resulting estimate $\hat h_{\rm eff}^{dp}(\tau,\nu)$ gives an estimate of the pilot leakage in the data branch,
\begin{equation}
    \hat \ell^{dp}(\tau,\nu) = \sqrt{E_p}\,\hat{h}_{\rm eff}^{dp}(\tau,\nu)\ast_{\sigma}x_{\rm dd}^p(\tau,\nu),
\end{equation}
which is subtracted from the received data signal,
\begin{equation}
    \tilde y_{\rm dd}^d(\tau,\nu) = y_{\rm dd}^d(\tau,\nu) - \hat\ell^{dp}(\tau,\nu).
\end{equation}
Since the pilot symbol is known at the receiver, the cancellation is exact up to the estimation error of the cross talk.
\subsection{Frame structure and Equalization}

We consider two frame structures: separate frames for pilot and data, assuming the channel stays constant between the frames, and a single frame is shared by both. Fig~\ref{fig:frame_structure} illustrates the shared-frame structure for the different filters. For the Sinc and Gauss-Sinc filters we use the configuration in Fig.~\ref{fig:Sinc_ginc_frame}. The Gaussian filter, however, keeps the effective channel localized, so it needs only a small pilot and guard region (Fig.~\ref{fig:gauss_frame}), which leaves more of the frame for data.

With this convention, the effective discrete DD-domain channel filter $h_{\mathrm{eff}}[k,l]$ 
is read from the received pilot symbols 
within the pilot region $\mathcal{P}$. 
The maximum-likelihood (ML) estimator is obtained from the samples of the
cross-ambiguity function between the received pilot pulsone \( y^p_{\mathrm{dd}}[k,l] \)
and the transmitted pilot pulsone \( x^p_{\mathrm{dd}}[k,l] \), when observed only within
the support set \(\mathcal{S}\)~\cite{mcvsZak}.
For \((k,l) \in \mathcal{S}\), we have
\begin{align}
\hspace{1.2cm}\hat{h}_{\mathrm{eff}}[k,l]
&= A_{y^p,x^p}[k,l] \notag\\[-2pt]
&\hspace{-2cm}= \sum_{k'=0}^{M-1}\sum_{l'=0}^{N-1}
y^p_{\mathrm{dd}}[k',l']\,x_{\mathrm{dd}}^{p^*}[k'-k,\,l'-l]\,
e^{-j2\pi \frac{l (k'-k)}{MN}}.
\label{eq:ml_estimator}
\end{align}
Assuming the pilot is shaped with the filter $w$, these are noisy samples of $h_{\mathrm{eff}}^{w}[k,l]$, so we stack them into a vector of length $MN$ that serves as the observation $\mathbf y_{\rm dd}$ in~\eqref{eq:mmse-matrix}, with $\mathbf y_{\rm dd}[kN+l+1]=\hat{h}_{\mathrm{eff}}[k,l]$. Applying the MMSE converter, which is computed once and reused for every realization, gives an estimate $\hat{\mathbf h}_{\mathrm{eff}}^{w'}$ of the effective channel for the data pulse-shaping filter $w'$. We then build the channel matrix with the same convention as in~\eqref{eq:sisomat}. For detection, we keep only the elements of the received vector at DD locations outside the pilot regions, and only the transmitted symbols at DD locations in the data region $\mathcal I$. The I/O relation in~\eqref{eq:sisomat} is then equalized with an MMSE equalizer.

Note that if $w'=w$, the estimator in~\eqref{eq:mmse-matrix} no longer converts between filters. It acts as a Wiener-type smoother of the raw channel estimate, using the DD-domain correlation structure encoded in the prior $\mathcal S$ to suppress noise beyond what the raw estimate provides. This does not remove the noise itself: it reduces the effect of the (colored) noise on the estimate by retaining the components where the channel dominates and suppressing those where noise dominates. The gain is roughly the ratio of the number of observed bins ($MN$) to the number of bins the channel effectively occupies, so it is largest at low SNR. At high SNR, the estimator approaches a least-squares fit and the gain vanishes. The gain also depends on how well $\mathcal S$ matches the true channel statistics, and a mismatched prior, such as the uniform one, can degrade performance.
\section{Simulations and Results}
\begin{figure}[t]
    \centering
\includegraphics[width=1\linewidth, trim = 0.5cm 4.5cm 0.3cm 4.7cm,clip]{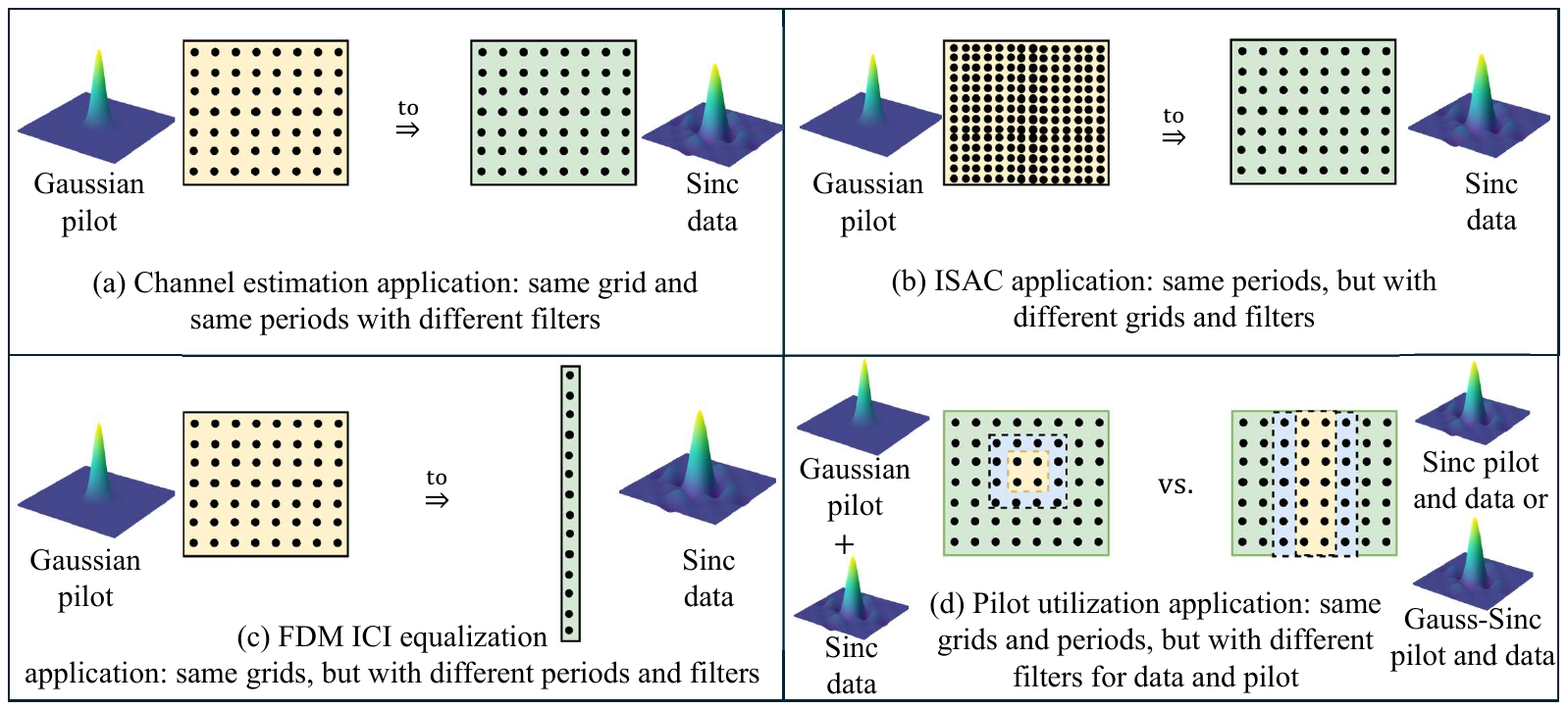}
    \caption{Considered configurations with their respective applications for simulations.}
    \label{fig:applic}
\end{figure}

The considered configurations with their respective applications have been illustrated in Fig~\ref{fig:applic}.
The simulation parameters have been illustrated in Table~\ref{tab:param}.
\begin{table}[h]
\centering
\caption{Simulation Parameters}
\label{tab:param}
\renewcommand{\arraystretch}{1.2}
\begin{tabular}{|c|c|}
\hline
\textbf{Parameters} & \textbf{Values} \\ \hline
Bandwidth & $B \in \{180,720,800,1280\}\;\rm kHz$ \\ \hline
Frame time  & $T_{\rm frame} \in \{0.6,1,1.2,3.2\}\;\rm ms$ \\ \hline
Doppler period & $\nu_p \in \{10,16,720\}\;\rm kHz$ \\ \hline
Maximum Doppler spread & $\nu_{\max} = 1\;\rm kHz$\\ \hline
MCS & LDPC (Table 5.1.3.1-1 in~\cite{3gpp38214_v16_2_0}) \\ \hline
BLER threshold & $0.1$ \\ \hline
Channel& Veh-A (Table 5 in~\cite{VehA}) \\\hline
\end{tabular}
\end{table}

The per path Doppler shifts are generated as $\nu_i = \nu_{\max}\cos(\theta)$ where $\theta$ is uniformly chosen on the $[0,2\pi]$. The filters under investigation have been specified in Table~\ref{tab:filters}. Parameters $\alpha_{\tau} = \alpha_{\nu} =1.584$ for the Gaussian filter and for the Gauss-Sinc filter $\alpha_{\tau} = \alpha_{\nu} = 0.044$ and $\Omega_{\tau} = \Omega_{\nu} = 1.0278$ have been chosen to ensure $99\%$ of the energy is preserved in both cases. The effective spectral efficiency is
$\mathrm{SE}_{\mathrm{eff}} = (1 - \mathrm{BLER})\, N_{\mathrm{info}}/(B\, T_{\rm frame})$,
where $N_{\mathrm{info}}$ is the number of information bits, $T_{\rm frame}$ is the total effective frame time, and the BLER is the achieved block error rate, constrained to at most $0.1$.
For separate frames, data and pilot have equal SNR. For SE analysis, the pilot-to-data power ratio (PDR) is $-5$~dB. Sinc and Gaussian pilots use a Sinc data filter, while Gauss-Sinc pilots use a Gauss-Sinc data filter.


\begin{table}[h]
    \centering
    \caption{Transmit Pulse-Shaping Filters}
    \begin{tabular}{|c|c|}
    \hline
        Filter Type & $w_{\rm tx}(\tau,\nu)$\\
        \hline
        Sinc & $\sqrt{BT}\,\mathrm{Sinc}(B\tau)\,\mathrm{Sinc}(T\nu)$ \\ \hline
        Gaussian & $ \left(\dfrac{2\alpha_\tau B^2}{\pi}\right)^{\frac14}\left(\dfrac{2\alpha_\nu T^2}{\pi}\right)^{\frac14} e^{-\alpha_\tau B^2\tau^2}\,e^{-\alpha_\nu T^2\nu^2}$ \\ \hline
        Gauss-Sinc & $\Omega_{\nu}\Omega_{\tau}\sqrt{BT}\mathrm{Sinc}(B\tau)\mathrm{Sinc}(\nu T)e^{-\alpha_{\tau}B^2\tau^2}e^{-\alpha_{\nu}T^2\nu^2}$\\
        \hline
    \end{tabular}
    \label{tab:filters}
\end{table}

\subsection{Channel Conversion and Window Size Performance for Different Filters}
The effective channel has infinite support. In the simulation we construct it over the range $[-2M,2M]\times[-2N,2N]$. The MMSE filter can estimate the effective channel at indices outside the observed window, which here gives an estimator matrix of size $16MN\times MN$. The MMSE filter provides two separate benefits. First, it reduces the effect of noise on the channel estimate, which matters most at low SNR. It does so by combining the noisy observation with the known statistics of the channel and noise, not by removing the noise itself. Second, the larger window recovers channel energy that falls outside the observed region, which matters most at high SNR, where this truncation error would otherwise set the error floor. Both lower the NMSE, defined as
\begin{equation*}
    \mathrm{NMSE} = \mathbb{E}\!\left[\frac{\|\mathbf{H}-\hat{\mathbf{H}}\|_{\rm F}^2}{\|\mathbf{H}\|_{\rm F}^2}\right],
\end{equation*}
where $\hat{\mathbf H}$ is the estimate of the channel matrix in~\eqref{eq:sisomat}.

\begin{figure}[t]
    \centering
    \includegraphics[width=0.8\linewidth]{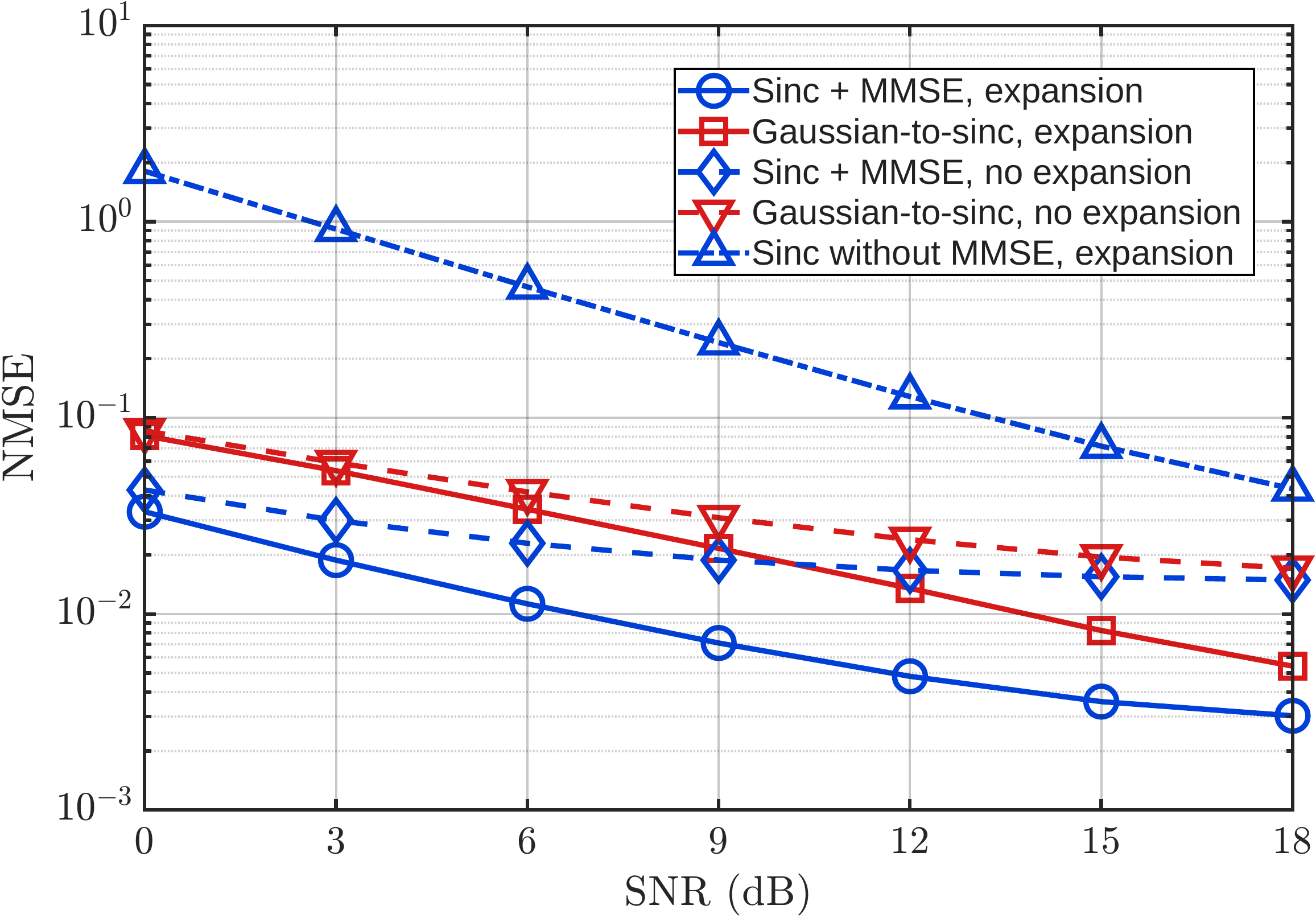}
    \caption{NMSE vs SNR for Sinc and Gaussian pilot pulse-shaping filters with Sinc data, with and without MMSE filtering and expansion for for $B = 720\;\rm kHz$ and $T = 1\;\rm ms$ with $\nu_p = 10\;\rm kHz$.}
    \label{fig:nmseplots}
\end{figure}

Fig~\ref{fig:nmseplots} shows the NMSE between the estimated channel and the data channel when Sinc is used for data in a separate frame and the pilot frame uses either the Gaussian or the Sinc filter. MMSE filtering substantially reduces the NMSE. With expansion, the NMSE
continues to decrease over the simulated SNR range, whereas without
expansion it approaches an error floor. Since pilot and data occupy
separate frames, these gains arise entirely from improved channel
estimation, without pilot--data interference. It's important to notice that since the energy for the Gaussian pulse is very localized, it experiences a smaller degradation when there's no expansion. 
\begin{figure}[t]
    \centering
    \includegraphics[width=0.9\linewidth]{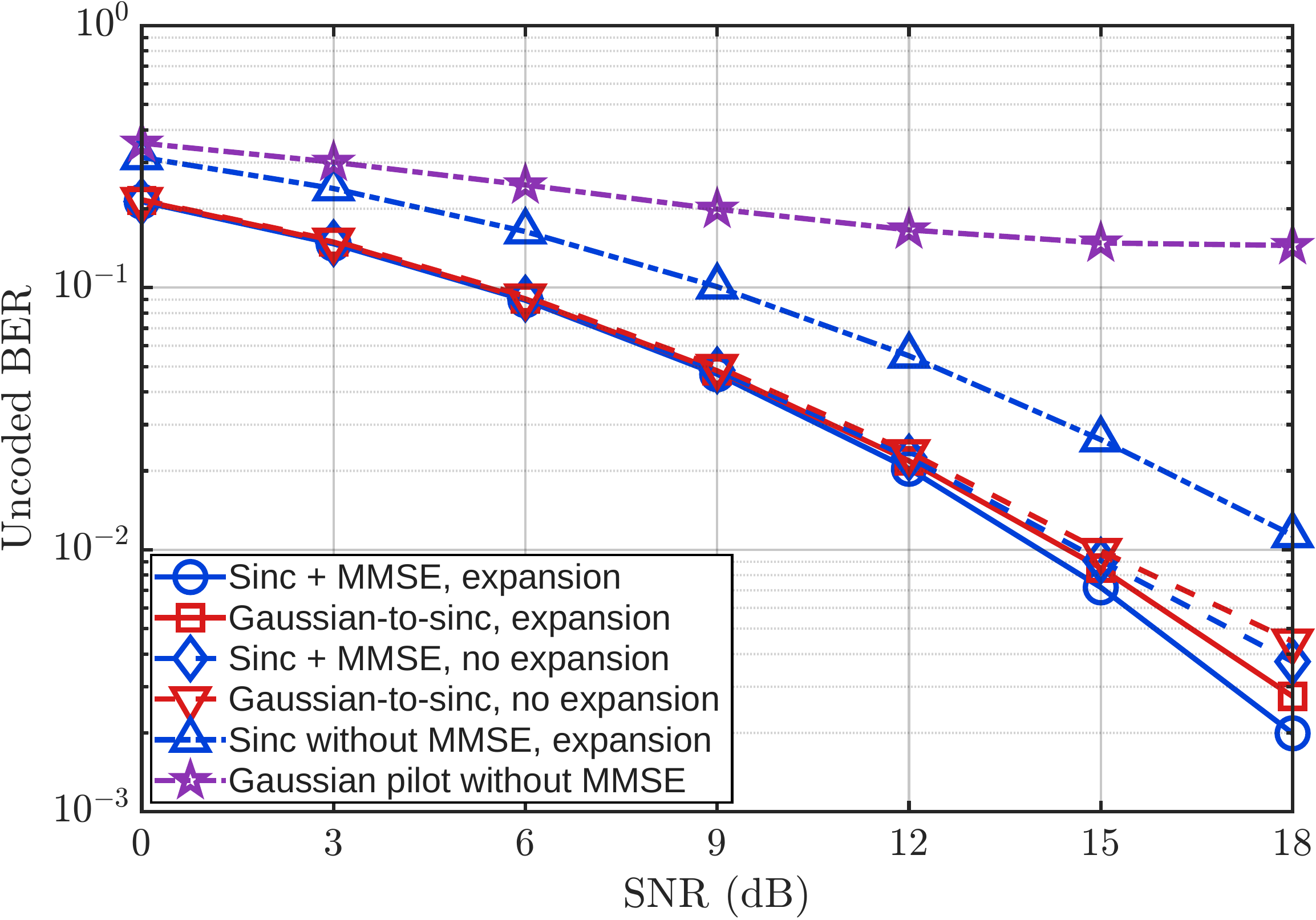}
    \caption{Uncoded 4-QAM BER versus SNR for Sinc and Gaussian pilot pulse-shaping filters with Sinc data, with and without MMSE filtering and expansion for for $B = 720\;\rm kHz$ and $T = 1\;\rm ms$ with $\nu_p = 10\;\rm kHz$.}
    \label{fig:BERplots}
\end{figure}
Fig~\ref{fig:BERplots} shows the Uncoded BER performance for the previously mentioned setting. The NMSE improvements also translate into lower BER. Expansion provides larger gains at high SNR, consistent with reduced truncation error. The Gaussian pilot without MMSE conversion performs worst because its effective channel differs from the Sinc data channel. Gauss-to-Sinc MMSE conversion largely closes this gap, matching the Sinc pilot with MMSE at low to moderate SNR and falling slightly behind at high SNR, consistent with the NMSE results. All MMSE-based methods provide approximately
$3\;\mathrm{dB}$ of SNR gain over the Sinc pilot without MMSE, demonstrating that the proposed method can improve channel estimation.

\subsection{Fine Grid Channel Estimation and Coarse Grid Data Transmission}
An extension to the previous results can be achieved by now changing the grid as well as the filters. A coarse grid has low delay and Doppler resolution, so the paths fall between grid points and their energy leaks across neighboring taps, which degrades the channel estimate and the detection performance. If a higher-resolution estimate is available, the MMSE conversion maps it onto the coarse grid and produces an effective channel much closer to the true one, which improves performance substantially.
\begin{figure}[b]
    \centering
    \includegraphics[width=0.9\linewidth]{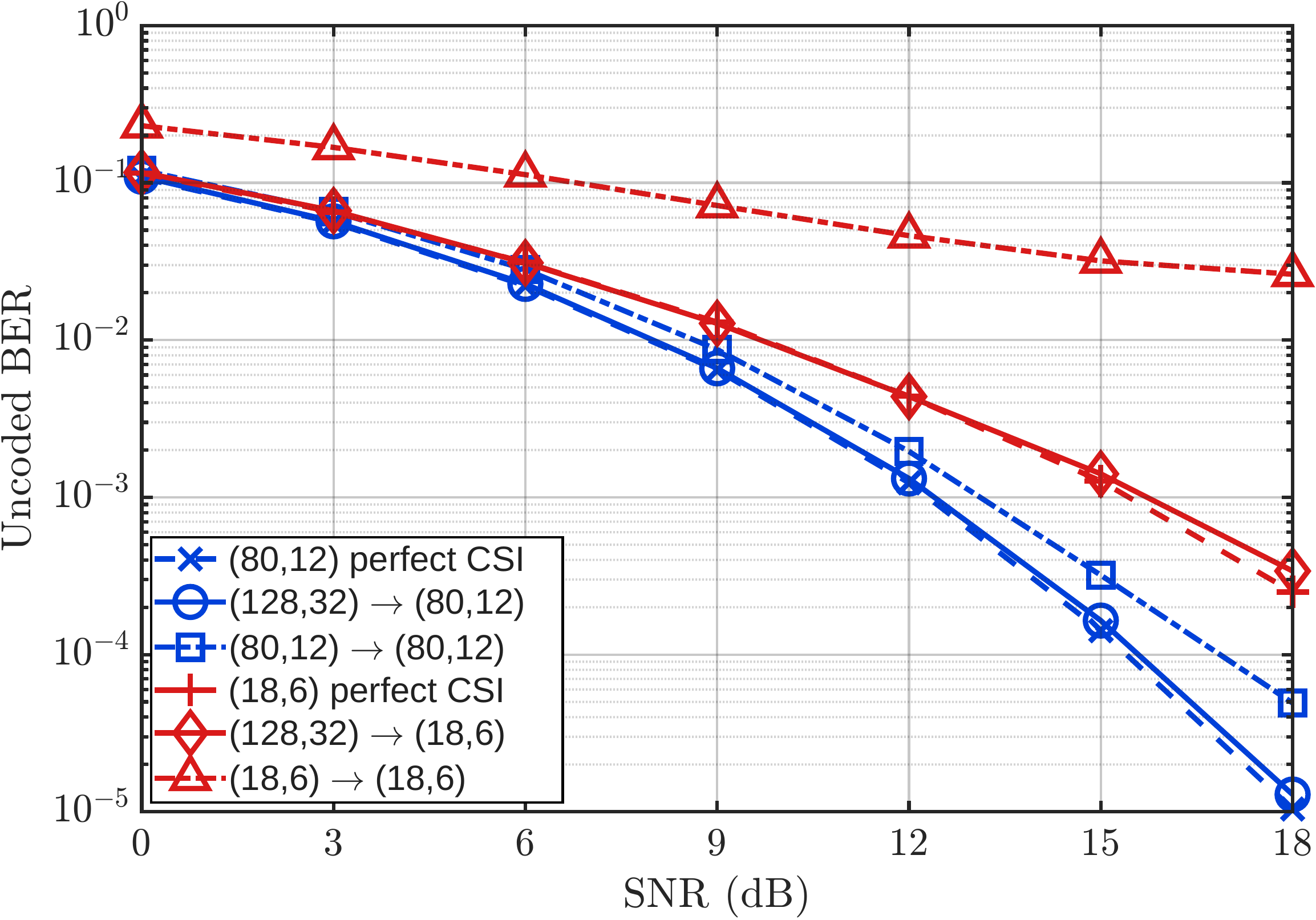}
    \caption{Uncoded 4-QAM BER for $(M,N)\to (M',N')$ grid change for channel estimation and data transmission for Gaussian pilot and Sinc data with $\nu_p = 10\;\rm kHz$.}
    \label{fig:gridchange}
\end{figure}
Fig~\ref{fig:gridchange} shows the uncoded 4-QAM BER for a fine-grid channel estimate converted to a coarse data grid, for a coarse estimate on the coarse grid, and for perfect CSI. The fine grid has bandwidth $1.28$~MHz and frame duration $3.2$~ms. The two coarse data grids use $800$~kHz with $1.2$~ms, and $180$~kHz with $0.6$~ms. The second coarse grid is nearly degenerate, Since most paths fall into the same bin, whereas the first is less degenerate, although some paths still share a bin. With a coarse estimate, the BER of the second grid floors because the estimate is poor, and the first grid improves more slowly with SNR than with perfect CSI. Converting the fine-grid estimate with the MMSE filter removes these limitations in both cases and brings the BER close to perfect CSI, demonstrating that the proposed method can serve as an enabler for ISAC.

\subsection{FDM Mode of Zak-OTFS}
A main difficulty of the FDM mode of Zak-OTFS ($M=1$) is channel acquisition. Its delay period is shorter than the delay spread, so it operates outside the crystalline regime and its I/O relation is not predictable. We therefore estimate the channel in the crystalline regime and convert it to the FDM mode, which should allow good communication performance without acquiring the channel in the FDM frame.
\begin{figure}[t]
    \centering
    \includegraphics[width=0.9\linewidth]{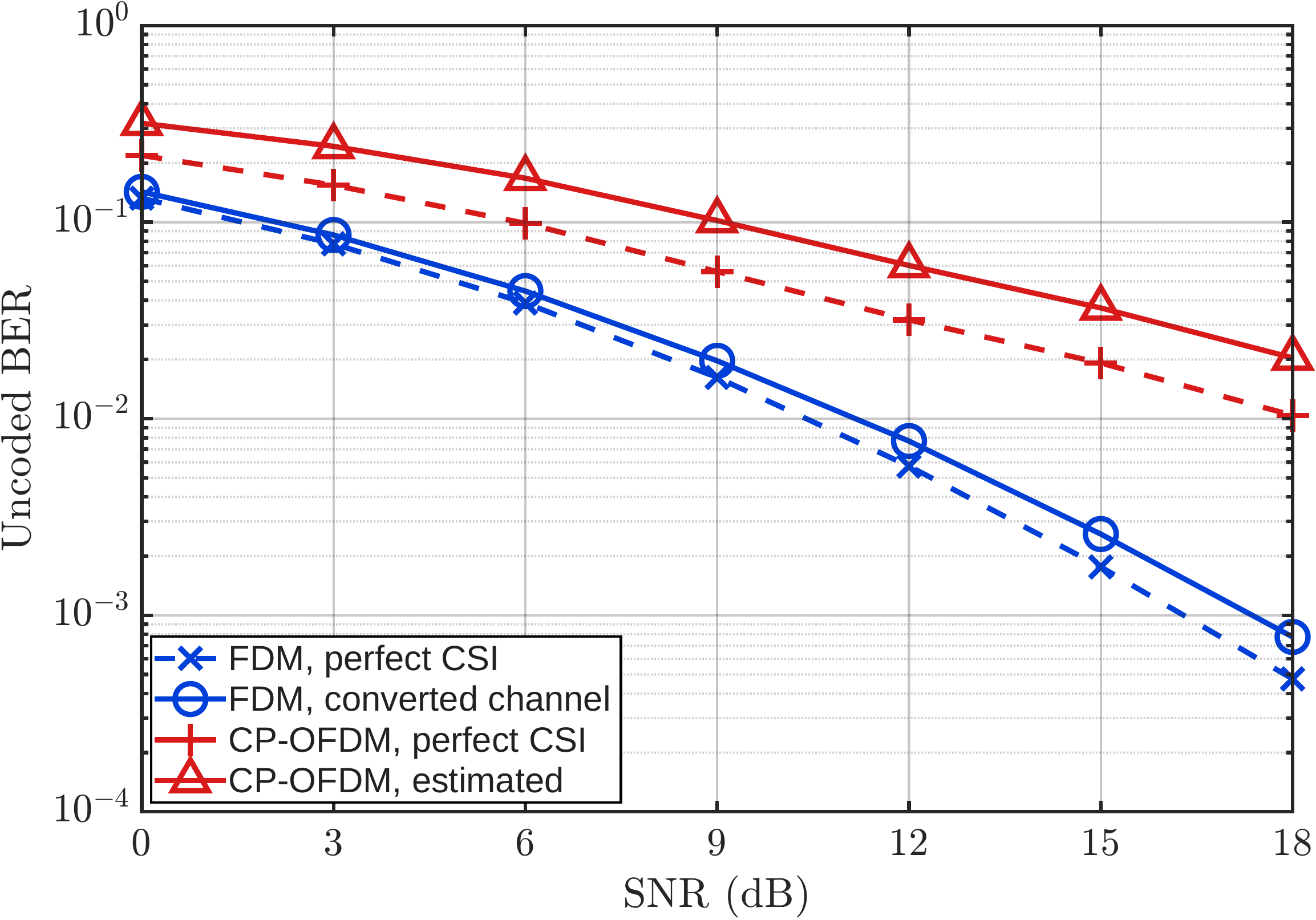}
    \caption{Uncoded 4-QAM BER vs SNR performance for FDM mode of Zak-OTFS and $15\;\rm kHz$ CP-OFDM in separate pilot and data frames for $B = 720\;\rm kHz$ and $T = 1\;\rm ms$ with $\nu_p = 10\;\rm kHz$.}
    \label{fig:FDmm}
\end{figure}

As illustrated in Fig~\ref{fig:FDmm} the uncoded BER obtained when the channel is estimated with a Gaussian pulse in the crystalline regime and then converted to the channel outside the crystalline regime is very close to the perfect-CSI case. Moreover, this approach outperforms conventional CP-OFDM. The results demonstrate the ability of this framework for enabling ICI equalization in FDM systems.

\subsection{Cross Talk Trade-off in The Shared Structure}
The main trade-off of the shared-frame structure is that it exchanges pilot-data cross-talk for better pilot utilization. When the cross-talk is small, this exchange is a net gain, Since the resources otherwise spent on a separate pilot frame carry data instead.
\begin{figure}[t]
    \centering
    \includegraphics[width=0.9\linewidth]{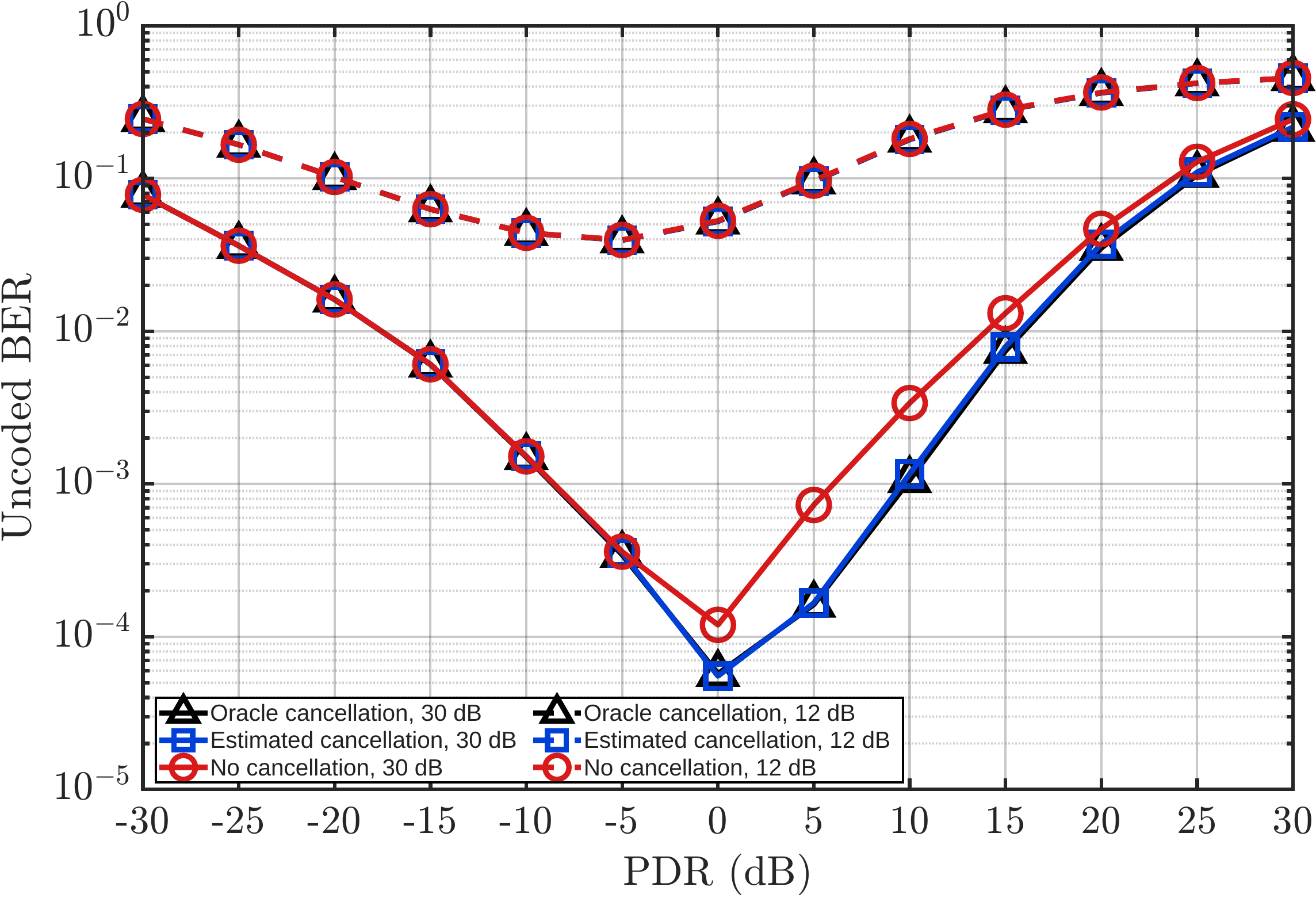}
    \caption{Uncoded 4-QAM BER vs PDR performance for TSNR values of $12$ and $30$ dB for same pilot-data frame for $B = 720\;\rm kHz$ and $T = 1\;\rm ms$ with $\nu_p = 10\;\rm kHz$.}
    \label{fig:BERvsPDR}
\end{figure}
Fig~\ref{fig:BERvsPDR} illustrates the uncoded BER vs PDR performance for two fixed total SNR (TSNR) values. We compare three receivers: no cancellation, which relies on the interference being small, cancellation using the MMSE estimate of the leakage, and oracle cancellation, where the exact leakage is known. At moderate TSNR, the three perform the same. At high TSNR and high pilot power, the pilot leakage into the data branch becomes large, so the gap between cancellation and no cancellation widens, and the estimated cancellation stays close to the oracle.

\subsection{Rate Benefits of the Shared Structure}
Part of the MMSE filter's gain comes from noise suppression, so we expect it to improve the performance of each pulse-shaping filter. We also expect the Gaussian filter to use the pilot more efficiently than the other two, since its localized effective channel needs only a small pilot and guard region. Its performance should nonetheless flatten at high SNR, limited by the accuracy of the filter conversion and by the pilot-data cross-talk. The Gauss-Sinc filter with MMSE should avoid much of this cross-talk and outperform both the Sinc and the Gaussian filters.

\begin{figure}[b]
    \centering
    \includegraphics[width=0.9\linewidth]{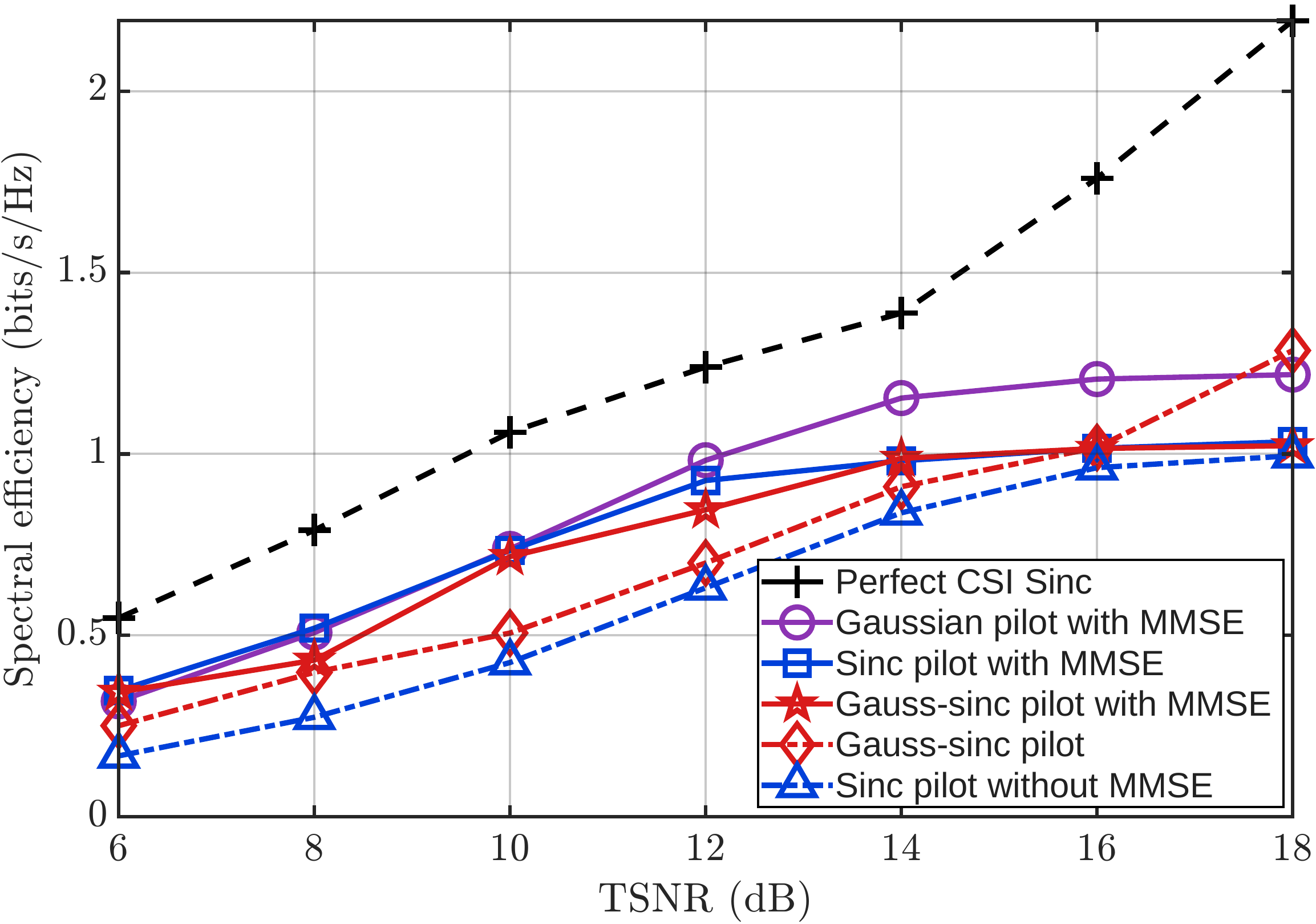}
    \caption{SE vs TSNR for different pilot and data filters using the same frame structure for $B = 720\;\rm kHz$ and $T = 1\;\rm ms$ with $\nu_p = 10\;\rm kHz$.}
    \label{fig:SEres}
\end{figure}
Fig~\ref{fig:SEres} illustrates the spectral efficiency vs TSNR for different pulse-shaping filers and different structures. In the Gauss-Sinc case, both data and pilot use the Gauss-Sinc pulse and in all other cases the data uses a Sinc pulse. The Gaussian-pilot curve is obtained without interference cancellation.
\begin{table}[h]
    \centering
    \caption{Achieved MCS for different methods and TSNR values.}
    \label{tab:achieved_mcs}
    \scriptsize
    \setlength{\tabcolsep}{1.5pt}
    \renewcommand{\arraystretch}{0.8}
    \resizebox{0.9\columnwidth}{!}{%
        \begin{tabular}{|c|c|c|c|c|c|}
            \hline
            \shortstack{TSNR\\(dB)}
            & \shortstack{Sinc\\no MMSE}
            & \shortstack{Sinc\\with MMSE}
            & \shortstack{Gauss\\pilot}
            & \shortstack{Gauss--Sinc\\MMSE}
            & \shortstack{Gauss--Sinc\\no MMSE} \\
            \hline
             6 &  0 &  3 & 2 & 3 &  2 \\
            \hline
             8 &  2 &  5 & 4 & 4 &  4 \\
            \hline
            10 &  4 &  7 & 6 & 7 &  5 \\
            \hline
            12 &  6 &  9 & 8 & 8 &  7 \\
            \hline
            14 &  8 &  9 & 9 & 9 &  9 \\
            \hline
            16 & 10 &  9 & 9 & 9 & 11 \\
            \hline
            18 & 11 & 11 & 9 & 9 & 13 \\
            \hline
        \end{tabular}%
    }
\end{table}
Table~\ref{tab:achieved_mcs} shows the achieved Modulation and Coding Schemes (MCS) specified in MCS Table index~1 of all of the methods. In this table, indices 0-9 use QPSK, 10-16 use 16QAM, and 17--28 use 64QAM, with the code rate increasing within each modulation order and dropping at each transition. We first compare the Gaussian pilot with the MMSE-based Sinc and Gauss-sinc pilots. Although it achieves a lower or equal MCS across the TSNR range, its SE is similar at low to moderate TSNR and higher at high TSNR. The Sinc pilot avoids channel conversion, giving it a higher MCS, while the Gaussian pilot's better pilot utilization offsets its lower MCS in SE. MMSE filtering also raises the MCS at low to moderate TSNR. At high TSNR, however, the uniform-prior assumption becomes unrealistic, and MMSE reduces to a weighted least-squares fit, causing the MMSE-based methods to saturate. The Gaussian pilot saturates at the highest SE due to its better pilot utilization. Without MMSE, Sinc flattens at high TSNR as energy leaks outside the observation window. Gauss-sinc outperforms Sinc at low to moderate TSNR, trails the MMSE-based methods, then continues improving and surpasses them at the highest TSNR.
\section{Conclusion}
In this paper, we developed an MMSE framework that converts a noisy effective-channel observation obtained under one configuration into an estimate of the effective channel under another. This allows pilots and data to use different pulse-shaping filters, information grids, and DD periods, and it performs well as long as the channel is estimated under the better configuration. With separate pilot and data frames, the framework yields a gain of about 3--4~dB. Using a Gaussian pilot improves SE by up to 20\% through better pilot utilization. Estimating the channel on a fine grid and transmitting data on a coarse grid reduces the uncoded BER by up to an order of magnitude compared with using the coarse grid for both. The same idea lets an effective channel obtained in the crystalline regime be used to recover the effective channel outside it. We also proposed a same-frame pilot and data structure and showed that it achieves SE gains over conventional Zak-OTFS methods in the low-to-moderate SNR regime.

\appendices

\section{Derivation of the DD-Domain Wiener--Hopf Equation}
\label{app:wh}
We seek $w_{\rm MMSE}(\tau,\nu)$ minimizing $\mathbb{E}[|\hat h_{\mathrm{eff}}^{w'}(\tau,\nu)-h_{\mathrm{eff}}^{w'}(\tau,\nu)|^2]$. By the orthogonality principle, the estimation error is orthogonal to the observation:
\begin{equation}
\mathbb{E}\big[(\hat h_{\mathrm{eff}}^{w'}(\tau,\nu)-h_{\mathrm{eff}}^{w'}(\tau,\nu))\,y_{\mathrm{\rm dd}}^*(\tau,\nu)\big] = 0.
\label{eq:app-orth}
\end{equation}
Substituting $\hat h_{\mathrm{eff}}^{w'}=w_{\rm MMSE}\ast_{\sigma} y_{\mathrm{\rm dd}}$ and $y_{\mathrm{\rm dd}}=h_{\mathrm{eff}}^{w}+n_{\mathrm{\rm dd}}$ gives
\begin{equation}
\begin{aligned}
&\mathbb{E}\Big[\big[w_{\rm MMSE}\ast_{\sigma}(h_{\mathrm{eff}}^{w}+n_{\mathrm{\rm dd}})-h_{\mathrm{eff}}^{w'}\big](\tau,\nu)\,\\
&\hspace{1cm}\big(h_{\mathrm{eff}}^{w^*}(\tau,\nu)+n_{\mathrm{\rm dd}}^*(\tau,\nu)\big)\Big] = 0.
\end{aligned}
\end{equation}
Since the channel and noise are uncorrelated and the noise is zero-mean, the cross terms
$\mathbb{E}[[w_{\rm MMSE}\ast_{\sigma} h_{\mathrm{eff}}^{w}]\,n_{\mathrm{\rm dd}}^*]$,
$\mathbb{E}[[w_{\rm MMSE}\ast_{\sigma} n_{\mathrm{\rm dd}}]\,h_{\mathrm{eff}}^{w^*}]$ and
$\mathbb{E}[h_{\mathrm{eff}}^{w'}\,n_{\mathrm{\rm dd}}^*]$ vanish. This leaves
\begin{equation}
\begin{split}
&\mathbb{E}\big[[w_{\rm MMSE}\ast_{\sigma} h_{\mathrm{eff}}^{w}](\tau,\nu)\,h_{\mathrm{eff}}^{w^*}(\tau,\nu)\big]\\
&+ \mathbb{E}\big[[w_{\rm MMSE}\ast_{\sigma} n_{\mathrm{\rm dd}}](\tau,\nu)\,n_{\mathrm{\rm dd}}^*(\tau,\nu)\big] \\
&= \mathbb{E}[h_{\mathrm{eff}}^{w'}(\tau,\nu)\,h_{\mathrm{eff}}^{w^*}(\tau,\nu)].
\end{split}
\label{eq:orth-reduced}
\end{equation}
Next, write out the twisted convolutions. Because $w_{\rm MMSE}$ and the phase factor $e^{j2\pi\nu'(\tau-\tau')}$ are deterministic, the expectation moves inside the integral:
\begin{equation}
\begin{split}
\iint w_{\rm MMSE}(\tau',\nu')\,
\mathbb{E}\big[
& h_{\mathrm{eff}}^{w}(\tau-\tau',\nu-\nu')\,h_{\mathrm{eff}}^{w^*}(\tau,\nu) \\
&\hspace{-2cm}+ n_{\mathrm{\rm dd}}(\tau-\tau',\nu-\nu')\,n_{\mathrm{\rm dd}}^*(\tau,\nu)
\Big]\,
e^{j2\pi\nu'(\tau-\tau')}\, d\tau'\, d\nu' \\
&\hspace{-2cm}= \mathbb{E}[h_{\mathrm{eff}}^{w'}(\tau,\nu)\,h_{\mathrm{eff}}^{w^*}(\tau,\nu)].
\end{split}
\end{equation}

Define the correlation functions
\begin{align*}
R_{XY}(\tau_1,\nu_1;\tau_2,\nu_2)&=\mathbb{E}[X(\tau_1,\nu_1)\,Y^*(\tau_2,\nu_2)],\\
R_{Y}(\tau_1,\nu_1;\tau_2,\nu_2)&=\mathbb{E}[Y(\tau_1,\nu_1)\,Y^*(\tau_2,\nu_2)].
\end{align*}
Since the channel and noise are uncorrelated, $R_Y=R_{h_{\rm eff}^{w}}+R_{n_{\rm dd}}$. The bracketed expectation therefore equals $R_Y(\tau-\tau',\nu-\nu';\tau,\nu)$ and the right-hand side equals $R_{XY}(\tau,\nu;\tau,\nu)$, which yields \eqref{eq:wiener-hopf-dd}. \hfill

\section{Per-Path Correlation Functions}
\label{app:perpath}
Assume the paths are zero-mean and uncorrelated, $\mathbb{E}[h_ih_k^*]=P_i\delta[i-k]$, and that $\tau_i,\nu_i$ are fixed. Using \eqref{eq:heff-per-path}, the autocorrelation of $h_{\mathrm{eff}}^{w}(\tau,\nu)$ is
\begin{align}
&R_{h_{\mathrm{eff}}^{w}}(\tau_1,\nu_1;\tau_2,\nu_2)
= \mathbb{E}\Big[\big[\sum_{i=1}^{L} h_i\, e^{j2\pi\nu_i(\tau_1-\tau_i)}A^{w}(\tau_1,\nu_1;\tau_i,\nu_i)\big]\nonumber
\\&\big[\sum_{k=1}^{L} h_k^*\, e^{-j2\pi\nu_k(\tau_2-\tau_k)}A^{w^*}(\tau_2,\nu_2;\tau_k,\nu_k)\big]\Big] \\
&= \sum_{i=1}^{L} \mathbb{E}[h_i h_i^*]\, e^{j2\pi\nu_i(\tau_1-\tau_2)}A^{w}(\tau_1,\nu_1;\tau_i,\nu_i)A^{w^*}(\tau_2,\nu_2;\tau_i,\nu_i) \nonumber\\
& + \underbrace{\sum_{i\neq k}\mathbb{E}[h_i h_k^*](\cdots)}_{=0} = \sum_{i=1}^{L} P_i\, e^{j2\pi\nu_i(\tau_1-\tau_2)}\nonumber \\
&\hspace{3.5cm}\,A^{w}(\tau_1,\nu_1;\tau_i,\nu_i)\,A^{w^*}(\tau_2,\nu_2;\tau_i,\nu_i).
\end{align}
The phase terms combine because $e^{j2\pi\nu_i(\tau_1-\tau_i)}e^{-j2\pi\nu_i(\tau_2-\tau_i)}=e^{j2\pi\nu_i(\tau_1-\tau_2)}$, so $\tau_i$ cancels. This is \eqref{eq:Rh-per-path}. In the argument pattern required by \eqref{eq:wiener-hopf-dd}, i.e.\ $(\tau_1,\nu_1)=(\tau-\tau',\nu-\nu')$ and $(\tau_2,\nu_2)=(\tau,\nu)$, the phase becomes $e^{-j2\pi\nu_i\tau'}$:
\begin{align}
&R_{h_{\mathrm{eff}}^{w}}(\tau-\tau',\nu-\nu';\tau,\nu)
=\nonumber \\ &\sum_{i=1}^{L} P_i\, e^{-j2\pi\nu_i\tau'}\,A^{w}(\tau-\tau',\nu-\nu';\tau_i,\nu_i)\,A^{w^*}(\tau,\nu;\tau_i,\nu_i).
\end{align}
The cross-correlation follows the same steps. Writing $h_{\mathrm{eff}}^{w'}$ with $A_i^{w'}$ in the first factor and $h_{\mathrm{eff}}^{w^*}$ in the second, the same cancellation of cross terms gives \eqref{eq:Rxy-per-path}. Evaluating at coincident arguments $(\tau_1,\nu_1)=(\tau_2,\nu_2)=(\tau,\nu)$, the phase equals one and
\begin{equation}
R_{h_{\mathrm{eff}}^{w'}h_{\mathrm{eff}}^{w}}(\tau,\nu;\tau,\nu)
= \sum_{i=1}^{L} P_i\, A^{w'}(\tau,\nu;\tau_i,\nu_i)\,A^{w^*}(\tau,\nu;\tau_i,\nu_i). 
\end{equation}

\section{From Per-Path Sums to the Scattering-Function Form}
\label{app:scatter}
For a known set of paths, define the scattering function
\begin{align}
&\mathcal S(\tau_0,\nu_0)=\sum_{i=1}^{L}P_i\,\delta(\tau_0-\tau_i)\,\delta(\nu_0-\nu_i),
 \\ & \iint \mathcal S\,d\tau_0\,d\nu_0=\sum_{i=1}^L P_i=1.
\end{align}
By the sifting property, for any integrable $f$, $\sum_i P_i f(\tau_i,\nu_i)=\iint \mathcal S(\tau_0,\nu_0)f(\tau_0,\nu_0)\,d\tau_0\,d\nu_0$. Applying this with
\begin{equation}
f(\tau_0,\nu_0)=e^{j2\pi\nu_0(\tau_1-\tau_2)}A^{w'}(\tau_1,\nu_1;\tau_0,\nu_0)\,A^{w^*}(\tau_2,\nu_2;\tau_0,\nu_0)
\end{equation}
to \eqref{eq:Rxy-per-path} gives \eqref{eq:Rxy-integral} exactly. The same substitution with $A^{w}$ in both factors gives the channel part of \eqref{eq:Rh-integral}. The noise term $R_{n_{\mathrm{\rm dd}}}$ is added by the uncorrelatedness of channel and noise (Appendix~\ref{app:wh}).

Replacing this delta-sum by a smooth density $\mathcal S$ is the change of prior: it is equivalent to treating the path locations $(\tau_i,\nu_i)$ as random with density $\mathcal S$, independent of the gains, so that the correlations average over both. For the uniform prior, a constant $\mathcal S$ can integrate to one only over a bounded region. Taking the DD fundamental region of area $\tau_p\nu_p$ gives $\mathcal S=1/(\tau_p\nu_p)=1$.
\section{MMSE Channel Conversion for Different Configurations}
\label{app:general}
Let $c=(w,B,T,\tau_p,\nu_p)$ and $c'=(w',B',T',\tau_p',\nu_p')$ denote the
configuration of the observed and target channels, i.e.\ everything that
changes the effective channel or its representation: the filter, the
bandwidth and duration, and the  grid periods. Both are views of the same $L$
paths,
\begin{align*}
Y(\tau,\nu) &= h_{\rm eff}^{c}(\tau,\nu) + n_{\rm dd}(\tau,\nu),\\
X(\tau,\nu) &= h_{\rm eff}^{c'}(\tau,\nu),
\end{align*}
where $h_{\rm eff}^{c}(\tau,\nu)=\sum_{i=1}^{L}h_i\,e^{j2\pi\nu_i(\tau-\tau_i)}A^{c}(\tau,\nu;\tau_i,\nu_i)$.
so the gains $h_i$ and locations $(\tau_i,\nu_i)$ are shared and only the
response $A^{c}$ depends on the configuration.

Unchanged steps: replacing $w\to c$ and $w'\to c'$ leaves the derivations of
Appendices~\ref{app:wh}--\ref{app:scatter} intact. The Wiener--Hopf
equation \eqref{eq:wiener-hopf-dd} follows from the orthogonality principle,
and $R_Y$ and $R_{XY}$ are the per-path and scattering-function expressions
\eqref{eq:Rh-integral} and \eqref{eq:Rxy-integral}. The only difference is that
$A^{c'}$ replaces $A^{w'}$ in $R_{XY}$.

Support of the prior: for the uniform prior, $\mathcal S$ is constant on
$\mathcal D=[0,\tau_{\max}]\times[-\nu_{\max},\nu_{\max}]$, i.e.\
$\mathcal S=1/(2\tau_{\max}\nu_{\max})$. When the periods differ,
$\mathcal D$ must fit inside both fundamental regions, 
\begin{equation}
\tau_{\max}<\min(\tau_p,\tau_p'),\quad \nu_{\max}<\tfrac12\min(\nu_p,\nu_p')\end{equation}. A prior uniform over the whole plane gives twisted-stationary covariances,
which is what makes a single $w_{\rm MMSE}$ valid. Truncating to
$\mathcal D$ is a numerical approximation of this.

Different  grids: the observation is sampled at $(k\tau_p/M,\,l\nu_p/N)$ and the target at
$(k'\tau_p'/M',\,l'\nu_p'/N')$, with $M=\tau_pB$, $N=\nu_pT$, $M'=\tau_p'B'$,
$N'=\nu_p'T'$. The matrix derivation of \eqref{eq:mmse-matrix} still gives
$\hat{\mathbf h}_{\rm eff}^{c'}=\mathbf R_{XY}\mathbf R_Y^{-1}\mathbf y_{\rm dd}$
, but $\mathbf R_{XY}\in\mathbb C^{M'N'\times MN}$ is now
rectangular:
\begin{equation}
\mathbf R_{XY}[k'N'+l'+1,\,kN+l+1]
=R_{XY}\Big(\tfrac{k'\tau_p'}{M'},\tfrac{l'\nu_p'}{N'};\tfrac{k\tau_p}{M},\tfrac{l\nu_p}{N}\Big).
\end{equation}
$\mathbf R_Y\in\mathbb C^{MN\times MN}$ depends only on the observation
configuration. The target configuration enters only through $A^{c'}$ and its
 grid in $\mathbf R_{XY}$.

\section{Closed form Solution for gaussian pilot and Sinc data}
\label{app:GS_proof}
\begin{table}[t]
\centering
\caption{Parameters of the Gauss-Sinc kernel $f_1(a,x,y,z)$ for the four
cross-channel integrals, with $P_\tau \triangleq \big(\tfrac{2\pi}{\alpha_\tau B^4}\big)^{1/4}$,
$a_\tau \triangleq \tfrac{\pi^2}{\alpha_\tau B^2}$,
$P_\nu \triangleq \big(\tfrac{2\pi}{\alpha_\nu T^4}\big)^{1/4}$,
$a_\nu \triangleq \tfrac{\pi^2}{\alpha_\nu T^2}$,
$\Delta\tau_i \triangleq \tau-\tau_i$, and $\Delta\nu_i \triangleq \nu-\nu_i$.}
\label{tab:kernel-params}
\renewcommand{\arraystretch}{1.5}
\setlength{\tabcolsep}{3.5pt}
\begin{tabular}{!{\vrule width 1.2pt}c|c|c|c|c|c|c!{\vrule width 1.2pt}}
\Xhline{1.2pt}
 & $P$ & $a$ & $x$ & $y$ & $z$ & $\varphi$ \\
\hline
$I_i^{pd(1)}(\tau)$     & $P_\tau$ & $a_\tau$ & $\nu_i+\tfrac{B}{2}$ & $\nu_i-\tfrac{B}{2}$ & $-2\pi\Delta\tau_i$ & $-2\pi\Delta\tau_i\nu_i$ \\
\hline
$I_i^{dp(1)}(\tau)$     & $P_\tau$ & $a_\tau$ & $\tfrac{B}{2}-\nu_i$ & $-\tfrac{B}{2}-\nu_i$ & $-2\pi\Delta\tau_i$ & $0$ \\
\hline
$I_i^{pd(2)}(\tau,\nu)$ & $P_\nu$ & $a_\nu$ & $\tfrac{T}{2}-\tau$ & $-\tfrac{T}{2}-\tau$ & $-2\pi\Delta\nu_i$ & $2\pi\Delta\nu_i\tau$ \\
\hline
$I_i^{dp(2)}(\tau,\nu)$ & $P_\nu$ & $a_\nu$ & $\tau+\tfrac{T}{2}$ & $\tau-\tfrac{T}{2}$ & $-2\pi\Delta\nu_i$ & $0$ \\
\Xhline{1.2pt}
\end{tabular}
\end{table}
Take the pilot pulse to be Gaussian and the data pulse to be Sinc:
\begin{align}
w_1^p(\tau) &= \left(\tfrac{2\alpha_\tau B^2}{\pi}\right)^{1/4} e^{-\alpha_\tau B^2\tau^2}, \\
w_2^p(\nu)  &= \left(\tfrac{2\alpha_\nu T^2}{\pi}\right)^{1/4} e^{-\alpha_\nu T^2\nu^2}, \\
w_1^d(\tau) &= \sqrt{B}\,\mathrm{Sinc}(B\tau), \\
w_2^d(\nu)  &= \sqrt{T}\,\mathrm{Sinc}(T\nu).
\end{align}
All four functions are real and even, so $w^{*}(-x)=w(x)$ and the conjugate-flip in
$I_i^{ab(1)},I_i^{ab(2)}$ can be dropped. Specializing \eqref{eq:heff-generic} to $(a,b)=(p,d)$ and $(d,p)$ gives the two delay-axis integrals
\begin{align}
I_i^{pd(1)}(\tau) &= \int \sqrt{B}\,\mathrm{Sinc}\big(B(\tau-\tau_i-\tau')\big)\,
\left(\tfrac{2\alpha_\tau B^2}{\pi}\right)^{1/4}\nonumber \\&\hspace{2cm} e^{-\alpha_\tau B^2\tau'^2}\,e^{-j2\pi\nu_i\tau'}\,d\tau', \\
I_i^{dp(1)}(\tau) &= \int \sqrt{B}\,\mathrm{Sinc}(B\tau')\,
\left(\tfrac{2\alpha_\tau B^2}{\pi}\right)^{1/4}\nonumber \\&\hspace{2cm}  e^{-\alpha_\tau B^2(\tau-\tau_i-\tau')^2}\,e^{-j2\pi\nu_i\tau'}\,d\tau',
\end{align}
and the analogous Doppler-axis integrals $I_i^{pd(2)}(\tau,\nu)$, $I_i^{dp(2)}(\tau,\nu)$ with
$(\tau,B,\alpha_\tau)\to(\nu,T,\alpha_\nu)$ and the phase $e^{j2\pi\nu'\tau}$ in place of $e^{-j2\pi\nu_i\tau'}$. 
All four integrals reduce to a single kernel,
\begin{equation}
I_i^{ab(m)} = P^{(m)}\, e^{j\varphi^{ab(m)}}\, f_1\!\big(\beta^{(m)},x^{ab(m)},y^{ab(m)},z^{(m)}\big),
\end{equation}
with the entries of Table~\ref{tab:kernel-params} and
\begin{align}
&f_1(a,x,y,z)\triangleq\int_{y}^{x}e^{-ag^{2}-jzg}\,dg
=\nonumber \\ &\frac{\sqrt{\pi}}{2\sqrt{a}}\,e^{-z^{2}/4a}
\Big[\operatorname{erf}\!\Big(\sqrt{a}\big(x+\tfrac{jz}{2a}\big)\Big)
-\operatorname{erf}\!\Big(\sqrt{a}\big(y+\tfrac{jz}{2a}\big)\Big)\Big].
\label{eq:f1-reduction}
\end{align}
To see this, write the Sinc as the band-limited Fourier integral
$\mathrm{Sinc}(Bt)=\tfrac{1}{B}\int_{-B/2}^{B/2}e^{j2\pi ft}\,df$ and integrate the Gaussian factor over the inner variable. After the substitution, each integral becomes a Gaussian integral over a finite interval, which is the same form of integrals that arises in the Gaussian-Sinc filter derivation of \cite{Gginc}, whose closed form is $f_1$ in \eqref{eq:f1-reduction}, so we reuse it without repeating the derivation. Hence, the closed form effective channels for the cross talks can be written as:
\begin{align}
h_{\mathrm{eff}}^{pd}(\tau,\nu) &= \frac{\sqrt{2\pi}}{BT(\alpha_{\tau}\alpha_{\nu})^{1/4}} \sum_{i=1}^{L} h_i\, e^{j2\pi(\nu-\nu_i)\tau}\,\nonumber
\\&f_1\!\Big(a_\tau,\, \nu_i+\tfrac{B}{2},\, \nu_i-\tfrac{B}{2},\, -2\pi(\tau-\tau_i)\Big)\,
\nonumber
\\&f_1\!\Big(a_\nu,\, \tfrac{T}{2}-\tau,\, -\tfrac{T}{2}-\tau,\, -2\pi(\nu-\nu_i)\Big), \\[6pt]
h_{\mathrm{eff}}^{dp}(\tau,\nu) &= \frac{\sqrt{2\pi}}{BT(\alpha_{\tau}\alpha_{\nu})^{1/4}} \sum_{i=1}^{L} h_i\, e^{j2\pi\nu_i(\tau-\tau_i)}\,
\nonumber
\\&f_1\!\Big(a_\tau,\, \tfrac{B}{2}-\nu_i,\, -\tfrac{B}{2}-\nu_i,\, -2\pi(\tau-\tau_i)\Big)\,
\nonumber
\\&f_1\!\Big(a_\nu,\, \tau+\tfrac{T}{2},\, \tau-\tfrac{T}{2},\, -2\pi(\nu-\nu_i)\Big).
\end{align}
\section{The MMSE filter in the presence of cross talk}
\label{app:reder}
The orthogonality principle requires
\begin{align}
&\mathbb{E}\big[\big[w_{\rm MMSE}(\tau,\nu)\ast_{\sigma}\big(h_{\mathrm{eff}}^{pp}(\tau,\nu)+\ell^{pd}(\tau,\nu)+n_{\mathrm{dd}}(\tau,\nu)\big)\nonumber\\&-h_{\mathrm{eff}}^{dd}(\tau,\nu)\big]
\big(h_{\mathrm{eff}}^{pp*}(\tau,\nu)+\ell^{pd^*}(\tau,\nu)+n_{\mathrm{dd}}^*(\tau,\nu)\big)\Big]=0 .
\end{align}
Expanding the product gives nine terms. Those with exactly one noise factor
vanish, because the noise is uncorrelated with the channel and the data. The
terms with a single $\ell(\tau,\nu)$ and no noise also vanish. Conditioned on
$h_{\mathrm{phy}}(\tau,\nu)$, the leakage is zero-mean, Since it is linear in the zero-mean data,
\begin{equation}
\mathbb{E}[\ell(\tau,\nu)\mid h_{\mathrm{phy}}]=h_{\mathrm{eff}}^{pd}(\tau,\nu)\ast_{\sigma} \mathbb{E}[x_{\mathrm{dd}}^{d}(\tau,\nu)]=0,
\end{equation}
while $h_{\mathrm{eff}}^{pp}(\tau,\nu)$, $h_{\mathrm{eff}}^{dd}(\tau,\nu)$ and $w_{\rm MMSE}(\tau,\nu)$ depend only on
$h_{\mathrm{phy}}(\tau,\nu)$. By the law of total expectation,
\begin{align}
&\mathbb{E}\big[[w_{\rm MMSE}(\tau,\nu)\ast_{\sigma} h_{\mathrm{eff}}^{pp}(\tau,\nu)]\,\ell^{pd^*}(\tau,\nu)\big]=\nonumber \\ & \mathbb{E}\big[[w_{\rm MMSE}(\tau,\nu)\ast_{\sigma}\ell^{pd}(\tau,\nu)]\,h_{\mathrm{eff}}^{pp*}(\tau,\nu)\big]=\nonumber \\ &
\mathbb{E}\big[h_{\mathrm{eff}}^{dd}(\tau,\nu)\,\ell^{pd^*}(\tau,\nu)\big]=0 .
\end{align}
The surviving terms are
\begin{equation}
\begin{aligned}
&\mathbb{E}\big[[w_{\rm MMSE}(\tau,\nu)\ast_{\sigma} h_{\mathrm{eff}}^{pp}(\tau,\nu)]\,h_{\mathrm{eff}}^{pp*}(\tau,\nu)\big] \nonumber \\
&\hspace{-0.5cm}+\mathbb{E}\big[[w_{\rm MMSE}(\tau,\nu)\ast_{\sigma} (\ell^{pd}(\tau,\nu)+n_{\mathrm{dd}}(\tau,\nu))]\\
&\hspace{0cm}\,(\ell^{pd^*}(\tau,\nu)+n_{\mathrm{dd}}^*(\tau,\nu))\big]=\mathbb{E}[h_{\mathrm{eff}}^{dd}(\tau,\nu)\,h_{\mathrm{eff}}^{pp*}(\tau,\nu)].
\end{aligned}
\label{eq:orth-ct}
\end{equation}
This is \eqref{eq:orth-reduced} with the noise $n_{\mathrm{dd}}(\tau,\nu)$ replaced by the effective noise
$\ell^{pd}(\tau,\nu)+n_{\mathrm{dd}}(\tau,\nu)$. The leakage is uncorrelated with the noise, so the effective noise has covariance
\begin{equation}
R_{n'}(\tau_1,\nu_1;\tau_2,\nu_2)=R_{\ell^{pd}}(\tau_1,\nu_1;\tau_2,\nu_2)+R_{n_{\mathrm{dd}}}(\tau_1,\nu_1;\tau_2,\nu_2),
\end{equation}
with $R_{\ell^{pd}}(\tau_1,\nu_1;\tau_2,\nu_2)=\mathbb{E}[\ell^{pd}(\tau_1,\nu_1)\ell^{pd^*}(\tau_2,\nu_2)]$. The leakage therefore acts as interference term added to the noise covariance. Setting $h_{\mathrm{eff}}^{pd}\equiv0$ gives $R_{\ell^{pd}}=0$ and recovers
\eqref{eq:wiener-hopf-dd}.

The Wiener--Hopf equation with cross-talk is then \eqref{eq:wiener-hopf-dd} with $R_{n_{\mathrm{dd}}}$ replaced by $R_{\ell}+R_{n_{\mathrm{dd}}}$:
\begin{equation}
\begin{aligned}
&\iint w_{\rm MMSE}(\tau',\nu')e^{j2\pi\nu'(\tau-\tau')}\\&\Big[R_{pp}(\tau-\tau',\nu-\nu';\tau,\nu)+R_{n'}(\tau-\tau',\nu-\nu';\tau,\nu)\Big]\,
\,d\tau'\,d\nu'\\
&\hspace{4cm}=R_{dd,pp}(\tau,\nu;\tau,\nu)
\end{aligned}
\label{eq:wiener-hopf-ct}
\end{equation}
where $R_{pp}$ and $R_{dd,pp}$ are the covariances of $h_{\mathrm{eff}}^{pp}(\tau,\nu)$ and the cross-covariance of $h_{\mathrm{eff}}^{dd}(\tau,\nu)$ with $h_{\mathrm{eff}}^{pp}(\tau,\nu)$, as before. The rest of the derivation is unchanged. We only replace $R_{n_{\mathrm{dd}}}$ by $R_{\ell^{pd}}+R_{n_{\mathrm{dd}}}$ in $R_Y$, and use the same sampling and indexing to form $\mathbf R_{XY}$ and $\mathbf R_Y$.

\bibliographystyle{IEEEtran}
\bibliography{bib}

@misc{Zak_over_ofdm,
  author = {Saif Khan Mohammed and Saurabh Prakash and
            Muhammad Ubadah and Imran Ali Khan and
            Ronny Hadani and Shlomo Rakib and
            Shachar Kons and Yoav Hebron and
            Ananthanarayanan Chockalingam and
            Robert Calderbank},
  title  = {{Zak-OTFS} over {CP-OFDM}},
  year   = {2025},
  note   = {arXiv:2508.03906 [eess.SP]}
}

@article{comp2,
author = {{Mattu, S. R., Mehrotra, N., Khan Mohammed, S. et al.}},
  title   = {Low-Complexity Equalization of {Zak-OTFS} in the Frequency Domain},
  journal = {npj Wireless Technology},
  volume  = {2},
  pages   = {9},
  year    = {2026},
  doi     = {10.1038/s44459-025-00011-0}
}

@misc{Zak_vs_ofdm,
  author = {Imran Ali Khan and Saif Khan Mohammed and Ronny Hadani and
            Ananthanarayanan Chockalingam and Robert Calderbank and
            Anton Monk and Shachar Kons and Shlomo Rakib and Yoav Hebron},
  title  = {Does {6G} Need a New Waveform: Comparing {Zak-OTFS} with {CP-OFDM}},
  year   = {2026},
  note   = {arXiv:2601.15602 [eess.SP]}
}

@article{fbMIMOZak,
  author  = {Faraz Barati and Rahul Kumar Jaiswal and Saif Khan Mohammed and Ronny Hadani and Jeffrey G. Andrews},
  title   = {{MIMO} {Zak-OTFS}: Channel Estimation, Detection, and Throughput Analysis},
  journal = {arXiv:2606.26420},
  year    = {2026},
  month   = Jun
}

@book{WHpf,
  author    = {T. Kailath and A. H. Sayed and B. Hassibi},
  title     = {Linear Estimation},
  publisher = {Prentice Hall},
  address   = {Upper Saddle River, NJ, USA},
  year      = {2000}
}

@article{doublyspread,
  author    = {P. A. Bello},
  title     = {Characterization of Randomly Time-Variant Linear Channels},
  journal   = {IEEE Transactions on Communication Systems},
  volume    = {11},
  number    = {4},
  pages     = {360--393},
  year      = {1963},
  doi       = {10.1109/TCOM.1963.1088793}
}

@article{optimal_receiver,
  author    = {S. Gopalam and H. Inaltekin and I. B. Collings and S. V. Hanly},
  title     = {{Optimal Zak-OTFS Receiver and Its Relation to the Radar Matched Filter}},
  journal   = {IEEE Open Journal of the Communications Society},
  volume    = {5},
  pages     = {4462--4482},
  year      = {2024},
  doi       = {10.1109/OJCOMS.2024.3418880}
}

@book{otfs_book,
  author    = {S. K. Mohammed and R. Hadani and A. Chockalingam},
  title     = {{OTFS Modulation -- Theory and Applications}},
  publisher = {IEEE Press -- Wiley},
  year      = {2024},
  month     = nov,
  isbn      = {978-1-119-89640-2}
}

@inproceedings{otfs,
  author    = {R. Hadani and A. Monk and M. Tsatsanis and A. J. Goldsmith and S. Shamai and M. F. Wong},
  title     = {Orthogonal Time Frequency Space Modulation},
  booktitle = {Proc. IEEE WCNC},
  pages     = {1--6},
  year      = {2017},
  month     = {Mar}
}

@misc{Hadani2018OTFSarxiv,
  author = {Ronny Hadani and Anton Monk},
  title  = {{OTFS}: A New Generation of Modulation Addressing the Challenges of {5G}},
  year   = {2018},
  note   = {arXiv:1802.02623 [cs.IT]}
}

@misc{BestReadingsOTFS,
  author       = {{IEEE Communications Society}},
  title        = {Orthogonal Time Frequency Space {(OTFS)} and Delay-{Doppler} Signal Processing},
  note         = {{IEEE} ComSoc Best Readings, Jun. 2022}
}

@article{mcvsZak,
  author    = {S. K. Mohammed and R. Hadani and A. Chockalingam and R. Calderbank},
  title     = {{OTFS:} Predictability in the {Delay-Doppler} Domain and its Value to Communication and Radar Sensing},
  journal   = {IEEE BITS the Information Theory Magazine},
  volume    = {3},
  number    = {2},
  pages     = {7--31},
  year      = {2023},
  month     = {Jun}
}

@misc{Zak_io,
  author = {Muhammad Ubadah and Saif Khan Mohammed and
            Ronny Hadani and Shachar Kons and
            Ananthanarayanan Chockalingam and Robert Calderbank},
  title  = {{Zak-OTFS} to Integrate Sensing the {I/O} Relation and Data Communication},
  year   = {2025},
  note   = {arXiv:2404.04182 [eess.SP]}
}

@misc{predictability,
  author = {Jayachandran, Jinu and
            Jaiswal, Rahul Kumar and
            Khan Mohammed, Saif and
            Hadani, Ronny and
            Chockalingam, Ananthanarayanan and
            Calderbank, Robert},
  title  = {{Zak-OTFS}: Pulse Shaping and the Tradeoff between
            Time/Bandwidth Expansion and Predictability},
  year   = {2024},
  note   = {arXiv:2405.02718 [eess.SP]}
}

@techreport{VehA,
  author       = {{ITU-R}},
  title        = {Guidelines for Evaluation of Radio Transmission Technologies for {IMT}-2000},
  institution  = {International Telecommunication Union Radiocommunication Sector (ITU-R)},
  number       = {Recommendation ITU-R M.1225},
  address      = {Geneva, Switzerland},
  year         = {1997}
}

@ARTICLE{schnider,
  author={Schniter, P.},
  journal={IEEE Transactions on Signal Processing}, 
  title={Low-complexity equalization of {OFDM} in doubly selective channels}, 
  year={2004},
  volume={52},
  number={4},
  pages={1002-1011},
  doi={10.1109/TSP.2004.823503}}

@ARTICLE{Gginc,
  author={Das, Arpan and Jesbin, Fathima and Chockalingam, Ananthanarayanan},
  journal={IEEE Transactions on Vehicular Technology}, 
  title={A {Gaussian-Sinc} Pulse Shaping Filter for {Zak-OTFS}}, 
  year={2026},
  volume={75},
  number={3},
  pages={4307-4322},
  doi={10.1109/TVT.2025.3609781}}

@techreport{3gpp38214_v16_2_0,
  author      = {{3rd Generation Partnership Project (3GPP)}},
  title       = {{TS 38.214: NR; Physical Layer Procedures for Data}},
  institution = {3GPP},
  number      = {TS 38.214},
  version     = {16.2.0},
  type        = {Technical Specification},
  year        = {2020},
  note        = {Release 16}
}

@ARTICLE{hybridZak,
  author={Muppaneni, Sai Pradeep and Yogesh, Vineetha and Chockalingam, Ananthanarayanan},
  journal={IEEE Open Journal of the Communications Society}, 
  title={A Hybrid {I/O} Relation Estimation Scheme for {Zak-OTFS} Receivers}, 
  year={2025},
  volume={6},
  number={},
  pages={8698-8713},
  doi={10.1109/OJCOMS.2025.3619570}}

@ARTICLE{ps_filter_des,
  author={Mehrotra, Nishant and Mattu, Sandesh Rao and Calderbank, Robert},
  journal={IEEE Wireless Communications Letters}, 
  title={Pulse Shaping Filter Design for Integrated Sensing and Communication With {Zak-OTFS}}, 
  year={2026},
  volume={15},
  number={},
  pages={2323-2327},
  doi={10.1109/LWC.2026.3677235}}

@article{hermit_bf,
      title={{Delay-Doppler} Pulse Shaping in {Zak-OTFS} Using {Hermite} Basis Functions}, 
      author={Fathima Jesbin and Ananthanarayanan Chockalingam},
        journal      = {arXiv:2510.17466},
  year         = {2025},
}

@article{unbiased_ISAC,
      title={{Zak-OTFS} for Mutually Unbiased Sensing and Communication}, 
      author={Nishant Mehrotra and Sandesh Rao Mattu and Robert Calderbank},
      journal      = {arXiv:2503.23540},
      year         = {2025},

}

@article{dualZak,
      title={{Delay-Doppler} Duality: Simplifying Exact Equalization of {Zak-OTFS} in Time or in Frequency}, 
      author={Mudasir Ahmad Sheikh and Robert Calderbank},
      journal = {arXiv:2610.16033},
      year    = {2026},
}

@misc{sensfast,
      title={Sensing Fast and Distant Targets in Fractional Overspread Channels with {Zak-OTFS} and Modular Arithmetic}, 
      author={Andrea Novero and Mudasir Ahmad Sheikh and Danish Nisar and Saif Khan Mohammed and Michele Zorzi and Robert Calderbank},
      journal = {arXiv preprint arXiv:2610.39110},
      year    = {2026},
}

\end{document}